\documentclass[11pt, leqno]{article}

\usepackage[T1]{fontenc}

\usepackage{amsmath}
\numberwithin{equation}{section}
\usepackage{graphicx}
\usepackage{adjustbox,float}
\usepackage{booktabs}
\graphicspath{{Figs/}}
\usepackage[dvipsnames]{xcolor}
\usepackage[plainpages=false, pdfpagelabels]{hyperref}
\hypersetup{hidelinks}

\newif \ifreview
\reviewfalse
\ifreview
\RequirePackage[mathlines]{lineno}[4.41]
\linenumbers
\colorlet{reviewcolor}{black!50}

\newcommand*\patchAmsMathEnvironmentForLineno[1]{
\expandafter\let\csname old#1\expandafter\endcsname\csname #1\endcsname
\expandafter\let\csname oldend#1\expandafter\endcsname\csname end#1\endcsname
\renewenvironment{#1}
{\linenomath\csname old#1\endcsname}
{\csname oldend#1\endcsname\endlinenomath}}
\newcommand*\patchBothAmsMathEnvironmentsForLineno[1]{
\patchAmsMathEnvironmentForLineno{#1}
\patchAmsMathEnvironmentForLineno{#1*}}
\patchBothAmsMathEnvironmentsForLineno{equation}
\patchBothAmsMathEnvironmentsForLineno{align}
\patchBothAmsMathEnvironmentsForLineno{flalign}
\patchBothAmsMathEnvironmentsForLineno{alignat}
\patchBothAmsMathEnvironmentsForLineno{gather}
\patchBothAmsMathEnvironmentsForLineno{multline}
\fi

\usepackage{todonotes}

\usepackage{amssymb}
\usepackage[mathscr]{eucal}
\DeclareMathAlphabet{\mathrsfso}{U}{rsfso}{m}{n}
\usepackage{dsfont}
\usepackage{mathtools}
\mathtoolsset{showonlyrefs=true}
\usepackage{amsthm}
\allowdisplaybreaks

\theoremstyle{plain}
\newtheorem{theorem}{Theorem}
\numberwithin{theorem}{section}
\newtheorem{lemma}[theorem]{Lemma}
\newtheorem{proposition}[theorem]{Proposition}
\newtheorem{corollary}[theorem]{Corollary}
\newtheorem{definition}[theorem]{Definition}
\newtheorem{example}[theorem]{Example}
\newtheorem{remark}[theorem]{Remark}
\newtheorem{assumption}[theorem]{Assumption}

\usepackage[
paperwidth=8.5in,
paperheight=11in,
top=1in,
bottom=1in,
left=1in,
right=1in,
includefoot
]{geometry}

\newcommand\Eb{\mathds{E}}

\newcommand\Ib{\mathds{1}}
\newcommand\Pb{\mathds{P}}
\newcommand\Rb{\mathds{R}}

\newcommand\PM{\mathcal{PMIM}}

\newcommand\Cc{\mathcal{C}}
\newcommand\Fc{\mathrsfso{F}}
\newcommand\Jc{\mathcal{J}}
\newcommand\Kc{\mathcal{K}}
\newcommand\Lc{\mathcal{L}}
\newcommand\Mc{\mathcal{M}}
\newcommand\Ft{\mathcal{F}_{\theta}}
\newcommand\Uc{\mathcal{U}}
\newcommand\Tc{\mathcal{T}}

\newcommand\al{\alpha}
\newcommand\eps{\varepsilon}

\newcommand\gam{\gamma}
\newcommand\lam{\lambda}
\newcommand\del{\delta}

\newcommand{\wh}[1]{\widehat{#1}}

\newcommand\It{\tilde{I}}
\newcommand\Jt{\tilde{J}}

\newcommand\dd{\mathrm{d}}
\newcommand\ee{\mathrm{e}}
\newcommand\ii{\mathrm{i}}

\providecommand{\keywords}[1]{\noindent\textbf{\textit{Keywords: }} #1}

\usepackage[
backend=biber,
style=ieee-alphabetic,
sorting=nyt,
giveninits=true,
]{biblatex}
\AtBeginBibliography{\footnotesize}

\renewenvironment{abstract}{\small\begin{center}{\bfseries\abstractname\vspace{-.5em}\vspace{0pt}}\end{center}\list{}{\leftmargin=0pt \rightmargin=0pt \listparindent=1.5em \itemindent=\listparindent \parsep=0pt plus 1pt}\item\relax}{\endlist}
\begin{document}

\title{\vspace{-1.5cm}On the solvability and regularization of\\ inverse investment problems}
\author{
Bahman Angoshtari\thanks{Department of Mathematics, University of Miami, Coral Gables, FL.  \textbf{e-mail}: \url{bangoshtari@miami.edu}} \and Thaleia Zariphopoulou\thanks{Departments of Mathematics and IROM, The University of Texas at Austin, Austin, TX., and the Oxford-Man Institute, University of Oxford, Oxford, UK. \textbf{e-mail}: \url{zariphop@math.utexas.edu}}}
\date{This version: December 16, 2026}

\maketitle
\vspace{-2em}

\begin{abstract}
	We study inverse investment problems in general complete markets, in which the value function is given and the utility function is to be found. Among other applications, such problems arise as the building blocks of predictable forward criteria. Their core mathematical object is a linear integral equation of the first kind whose solvability has remained open beyond two special cases, namely, the binomial and Black--Scholes models. Under mild assumptions, we first provide the necessary and sufficient condition for this equation to have a solution in a broader class of functions beyond inverse marginals, producing results of independent interest. We then solve the inverse investment problem by providing sufficient conditions for this solution to be a suitable inverse marginal. Computing the solution raises the further issue of its stability, which, to the best of our knowledge, has not been addressed at all so far, even in the two most popular cases. We characterize the unstable case, which includes the Black--Scholes model and, more generally, every pricing kernel with a density. We remedy the instability by a regularized solution and establish its rate of convergence. Applied to the two benchmark models, the theory recovers all known solutions and goes considerably beyond the results in the literature.
\end{abstract}


\section{Introduction}\label{sec:intro}
Inverse optimal control seeks to recover the objective of a control problem from its solution. In its standard form, introduced by \cite{Kalman1964}, a control is given, and the task is to find an objective under which it is optimal. When the optimal value is given instead, one obtains the inverse optimal value problem; see \cite{AhmedGuan2005} and the references therein. In this paper, we study a problem of this kind for an agent who invests in a complete market. Her value function, rather than her investment strategy, is given, and her utility function is to be recovered from it. We refer to this problem as the \emph{inverse investment problem}. As with any inverse problem, the fundamental questions are the existence of such a utility function, its uniqueness, and its stability with respect to perturbations of the given value function. To date, these questions have remained open for general complete markets. We answer all three, with conditions for existence and uniqueness, a characterization of stability, and a regularized solution for the unstable case.

To motivate the reader, we first recall how inverse investment problems arise in forward performance criteria and their role. These criteria (also called forward utilities) analyze optimal investment and consumption choices in a progressively measurable framework that accommodates upcoming model choices, stochastic modification of risk preferences, and random investment horizons. They give rise to inverse problems as time consistency needs to be preserved forward in time. They were introduced by the second author and M. Musiela in the early 2000s to remedy some stringent assumptions in the classical expected utility framework and indifference pricing, where the model (or a model family), the preferences, and the horizons (or their distribution) are pre-assigned at the outset. Since then, a substantial body of work has been developed in, among others, optimal portfolio choice, indifference valuation, entropic risk measures, optimized certainty equivalents, pension fund management, long-term investments, recursive preferences, agent competition, and mean field games. Providing complete references is outside the scope herein. We refer the reader to the review article by M. Musiela \cite{Musiela2024} and further readings in the representative collection of works introduced in \cite{LiangZariphopoulou2024}.

A popular class of forward criteria, due to their practical applications and intuitive aspects, is that of predictable forward criteria introduced by \cite{AZZ20} in the binomial model. They consist of predictable utility processes, $U_1,\ldots,U_n,\ldots$, at discrete times $t_1,\ldots,t_n,\ldots$ with $U_n$ being $\Fc_{n-1}$ measurable, where $\Fc_{n-1}$ describes the information pertinent to model selection, risk preferences, and horizon choice by time $t_{n-1}$. At initial time $t=0$, a deterministic utility $U_1$ is prescribed together with the market model $\Mc_{[0,t_1)}$ for $[0,t_1)$. Within $[0,t_1)$, the expected utility problem is the classical one. At $t_1$, a revised (if needed) market model $\Mc_{[t_1,t_2)}$ for $[t_1,t_2)$ is specified, which is by itself an $\Fc_{t_1}$ measurable model choice operation (contrary to the classical case in which the upcoming model has been pre-committed to at time $t=0$). Then, one needs to determine an $\Fc_{t_1}$ measurable random variable $U_2$ such that if one solves the new expected utility problem in $[t_1,t_2)$, with the latter as terminal utility at $t_2$, the value function at $t_1$ coincides with $U_1$. An inverse problem then arises in which the initial utility is given and the terminal one must be found. This iterative procedure repeats giving rise to sequential inverse investment problems, denoted by $\mathcal{P}_{n-1,n}$, cast within ``$\Fc_{n-1}$'' measurable stochastically changing market models $\Mc_{[n-1,n)}$, $n=1,\ldots$.

Since \cite{AZZ20}, these inverse problems have appeared in the following works. In a parallel work that originates from a different problem, \cite{Kallblad2020} studied the inverse problem in the Black--Scholes model, under the name of Black's inverse investment problem. \cite{StrubZhou2021} showed that, in a general complete market, the inverse problem has an associated integral equation and used it to study how the risk tolerance changes from the initial utility to the terminal one. They did not address the solvability of the integral equation or the existence of forward criteria. Within the binomial model, \cite{LiangStrubWang2023} considered evaluation that is less frequent than trading, with applications to human-machine interactions. Note, however, that their inverse problem is a special case of the one in \cite{AZZ20}, since each revision time therein offers the possibility of a revision and not an obligation. Beyond the binomial model, the first author established in \cite{Angoshtari23} the existence of predictable forward criteria in conditionally complete markets, which include continuous-time models and are the most general market setting treated to date. In this setting, every realization of the model $\Mc_{[n-1,n)}$ above is a complete market model, in a manner made precise therein. Finally, \cite{AD24} extended these criteria to rank-dependent utility. Other works on predictable forward criteria circumvent the inverse problem by specializing to a specific model and to specific utility functions. \cite{Waldon2024} considered linear and quadratic utility functions in a robust version of the binomial model, and \cite{LiangStrubWang2026} considered exponential utility functions in binomial multi-agent and mean field games with relative performance concerns. In the same vein, \cite{WangWong2026} considered exponential utility functions in a binomial model with exploratory controls.

The inverse problems discussed above are all versions of the following inverse investment problem (IIP): for a given input $V$, find $U$ such that, in a given probability space $(\Omega,\Fc,\Pb)$,
\begin{equation}\label{eq:InvProblem}
	V(x)=\sup_{X}\Big\{\Eb\left[U(X)\right]\,:\,X\ge0,\;\Eb[ZX]\le x\Big\},\qquad x>0,\tag{IIP}
\end{equation}
where $Z$ is the pricing kernel of a complete market, that is, a positive random variable with $\Eb[Z]=1$, and $U$ and $V$ belong to the set of utility functions
\begin{align}\label{eq:Uc}
	\Uc := \Big\{u\in\Cc^2\big((0,\infty)\big)\,:\,u'>0,\;u''<0,\;u'(0^+)=\infty,\;u'(\infty)=0\Big\}.
\end{align}
Starting with initial wealth $x>0$, the agent can attain any terminal wealth $X\ge0$ that satisfies the budget constraint $\Eb[ZX]\le x$, and the supremum is over all such $X$. In each of the problems $\mathcal{P}_{n-1,n}$ above, $V$ is the given initial utility, $U$ is the terminal utility to be found, and the complete market is a realization of the model $\Mc_{[n-1,n)}$.

Problem \eqref{eq:InvProblem} can be reduced to an integral equation for the inverse marginal function of $U$. Let $I:=(V')^{-1}$ and $J:=(U')^{-1}$ denote the inverse marginals of $V$ and $U$. By Lemma~\ref{lem:Euler} in the appendix, $U$ solves \eqref{eq:InvProblem} if and only if $J$ satisfies the integral equation
\begin{equation}\label{eq:IntegralEq}
	\Eb\big[Z\,J(yZ)\big]=I(y),\qquad y>0,\tag{IE}
\end{equation}
and the expected utility $\Eb\big[U\big(J(V'(x)Z)\big)\big]$ is finite and equal to $V(x)$ at a single point $x>0$. Of these conditions, the main one is the integral equation. It determines the inverse marginal $J$ and, thus, the utility function $U$ up to an additive constant.

The main effort in solving problem \eqref{eq:InvProblem}, thus, lies in solving the integral equation \eqref{eq:IntegralEq}. This integral equation has been considered in several of the works discussed above. In the binomial model, \cite{AZZ20} derived the functional equation to which \eqref{eq:IntegralEq} specializes, and provided an infinite series solution and a condition for its convergence. \cite{LiangStrubWang2023} stated an iterated version of the same solution. Both works showed that the series solution is an inverse marginal, provided that a function constructed from $I$ is strictly monotone. In the Black--Scholes model, \cite{Kallblad2020} characterized the admissible value functions by inverting the Weierstrass transform, which yields necessary and sufficient conditions for \eqref{eq:IntegralEq} to have a solution that is an inverse marginal. For a general pricing kernel, \cite{StrubZhou2021} derived \eqref{eq:IntegralEq} but left its solvability open. In particular, they argued that the Fourier transform cannot be directly applied as inverse marginals are typically not integrable; see Remark~2.6 therein. \cite{Angoshtari23} solved \eqref{eq:IntegralEq} by the Fourier transform of tempered distributions. The solution exists and is unique in a broad class of functions, but only under abstract sufficient conditions that are stated through the candidate solution rather than through $V$ and $Z$. It is an explicit inverse marginal when $I$ is a mixture of power functions. Finally, \cite{AD24} turned the rank-dependent extension of \eqref{eq:IntegralEq} into a well-posed Volterra equation, for an atomless pricing kernel and under conditions on the distortion function. These conditions exclude the case of expected utility, even in the Black--Scholes model.

These results leave three questions open for a general pricing kernel. The first question is the \emph{solvability} of \eqref{eq:IntegralEq}, that is, the existence and uniqueness of its solution within a broad class of functions that contains inverse marginals but is not limited to them. The existing results are tied to a specific model or yield sufficient conditions only. In particular, no broad class of functions is known in which a condition on $V$ and $Z$ is necessary as well as sufficient for \eqref{eq:IntegralEq} to have a unique solution. The second question is the \emph{regularity} of the solution, that is, whether it is an inverse marginal, which is required for obtaining a solution of the inverse investment problem \eqref{eq:InvProblem}. This question is separate from the first one, since a solution in a broad class of functions need not be an inverse marginal. The available conditions are specific to the binomial model in \cite{AZZ20} and \cite{LiangStrubWang2023}, and limited to mixtures of power functions in \cite{Angoshtari23}. In the Black--Scholes model, the key condition of \cite[Theorem~3.3]{Kallblad2020} requires the solution itself to be nonnegative. Thus, in practice, it can be verified only with the solution at hand. The third question is the \emph{stability} of the solution, that is, whether a small error in $I$ leads to a small error in the solution. This question is crucial for computation, since any numerical method replaces $I$ with an approximation. Equation \eqref{eq:IntegralEq} is a linear integral equation of the first kind, and such equations are known to be unstable in general. \cite{Kallblad2020} recognized the ill-posedness of the problem in the Black--Scholes model but did not address it, and the works on a general pricing kernel did not mention it.

Our main contribution is threefold, as we answer each of these three questions for a general pricing kernel. Firstly, we analyze the solvability of \eqref{eq:IntegralEq} in a broad class of functions, denoted by $\Jc_\theta$. Elements of $\Jc_\theta$ are functions that can be decomposed into two components, the first being a mixture of power functions and the second being a weighted square integrable function; see Definition~\ref{def:Jc}. Under a mild assumption, Theorem~\ref{thm:IntEq} shows that \eqref{eq:IntegralEq} has at most one solution in $\Jc_\theta$, and that this solution exists if and only if a single condition on $I$ and $Z$ holds. The theorem also provides the solution in semi-explicit form, with the power-mixture component in closed form and the square integrable component up to a Fourier inversion. To the best of our knowledge, no earlier work uses such a decomposition, and our necessary and sufficient existence condition is new in the literature.

Secondly, in Theorem~\ref{thm:InvMarg}, we provide a sufficient condition on $I$ and $Z$ for the solution characterized by Theorem~\ref{thm:IntEq} to be an inverse marginal. Note that, as an element of $\Jc_\theta$, this solution need not be smooth, monotone, or even continuous, whereas an inverse marginal is continuously differentiable and decreasing. The condition may appear technical, but it has a simple reading in terms of the risk tolerance; see the discussion after Theorem~\ref{thm:InvMarg}. Loosely speaking, it requires that the square integrable component change the risk tolerance by less than the smallest risk tolerance carried by the power-mixture component. In contrast to the available conditions, it is stated on the primitives $I$ and $Z$, it holds for a general pricing kernel, and it is not limited to mixtures of power functions. With this condition at hand, Theorem~\ref{thm:InvProblem}, the main result of the paper, provides the utility function that solves the inverse investment problem \eqref{eq:InvProblem}, under conditions that are all verifiable from $V$ and $Z$.

Thirdly, in Proposition~\ref{prop:WellPosed}, we provide the necessary and sufficient condition for the stability of the solution, in terms of the distribution of the pricing kernel $Z$ alone. The unstable case turns out to be the more common one, as it includes every pricing kernel with a density and, in particular, the Black--Scholes model. For this case, we remedy the instability by Tikhonov regularization. Proposition~\ref{prop:Tikhonov} and Corollary~\ref{cor:SourceCondition} establish the convergence of the regularized solution and its rate of convergence. To the best of our knowledge, the instability of the solution has not been addressed before.

After addressing these three questions, we examine whether the choice of the parameter $\theta$ of the class $\Jc_\theta$ matters, and we show that it does not under a condition that holds in a large class of models, including the Black--Scholes model. We conclude the paper by applying the theory to two benchmark models, namely, the binomial model, in which the solution is stable for all but one value of $\theta$, and the Black--Scholes model, in which it is unstable. In both models, we recover the known solutions and go beyond the existing results.

The rest of the paper is organized as follows. In Section~\ref{sec:IntEq}, we introduce the class $\Jc_\theta$ and establish the existence and uniqueness of the solution of the integral equation \eqref{eq:IntegralEq} in this class. In Section~\ref{sec:InverseMarginalSol}, we provide a sufficient condition for the solution to be an inverse marginal, and we use it to solve the inverse investment problem \eqref{eq:InvProblem}. In Section~\ref{sec:Regular}, we characterize when the solution is unstable, in which case we remedy the instability by a regularized solution and establish its rate of convergence. In Section~\ref{sec:Tilt}, we show by an example that the choice of the parameter $\theta$ can matter, and we provide a sufficient condition under which it does not. In Section~\ref{sec:Examples}, we derive the solution of the inverse investment problem in the binomial and Black--Scholes models, and we compare the results with the existing ones. Technical proofs are included in Appendices~\ref{app:proofs}--\ref{app:proofs-Tilt}.

\section{Solution of the integral equation (IE)}\label{sec:IntEq}
In this section, we study the solvability of the integral equation \eqref{eq:IntegralEq}. We do this in a broad class of functions $\Jc_\theta$, introduced in Definition~\ref{def:Jc}. Theorem~\ref{thm:IntEq} then shows that, under the mild Assumption~\ref{asmp:IntEq}, the equation has at most one solution in $\Jc_\theta$, and it provides the necessary and sufficient condition for this solution to exist, together with the solution in semi-explicit form.

For the rest of the paper, we denote by $F$ the cumulative distribution function of $Z$, which satisfies $F(0)=0$ and $\int_0^\infty\dd F(z)=\int_0^\infty z\,\dd F(z)=1$. The integral equation \eqref{eq:IntegralEq} then reads
\begin{equation}\label{eq:J-IntEq}
	\int_0^\infty z\,J(yz)\,\dd F(z)=I(y),\qquad y>0.\tag{IE$'$}
\end{equation}
In this section, we solve \eqref{eq:J-IntEq} as an equation for an unknown function $J$, without requiring that $I$ and $J$ be inverse marginals. We return to this requirement in Section~\ref{sec:InverseMarginalSol}.

\begin{remark}
	Although the setting of this section is broader than that of the inverse investment problem \eqref{eq:InvProblem}, we keep the terminology of that problem, such as ``pricing kernel'' and ``risk-aversion measure''. This is done for convenience and to match the terminology of the later sections.\qed
\end{remark}

Neither the uniqueness nor the existence of a solution of \eqref{eq:J-IntEq} is trivial. Equation \eqref{eq:J-IntEq} is a linear integral equation of the first kind, and equations of this kind may admit many solutions. In the binomial model, for instance, \cite{AZZ20} provide an example with infinitely many inverse-marginal solutions, which differ from one another by oscillatory terms. This suggests that uniqueness requires restricting the behavior of the solutions near zero and infinity. Existence is an even more delicate matter. The left side of \eqref{eq:J-IntEq} averages $J$ over the pricing kernel, and averaging over a kernel with a density is a smoothing operation. Thus, by the very nature of the integral equation, existence requires a regularity condition on $I$ relative to $F$.

We now introduce the class $\Jc_\theta$ of functions in which we seek a solution of \eqref{eq:J-IntEq}.

\begin{definition}\label{def:Jc}
	\noindent $(i)$ A function $g:(0,\infty)\to\Rb$ is a power-mixture inverse marginal (PMIM) if it is represented as
	\begin{equation}\label{eq:PMIM}
		g(y)=\int_0^\infty y^{-1/\gam}\,m(\dd \gam),\qquad y>0,
	\end{equation}
	for a finite nonnegative Borel measure $m$ on $(0,\infty)$ with $\operatorname{supp}(m)\subseteq[\gam_0,\infty)$ for some constant $\gam_0>0$. We refer to $m$ as the risk-aversion measure of $g$, and $\PM$ denotes the set of all PMIMs. We admit the zero measure, so that $\PM$ contains the zero function.

	\noindent $(ii)$ Let $\theta\in\Rb$ be a constant, which we call the tilting parameter.\footnote{The name originates from condition \eqref{eq:Lc}, which reads $\int_{-\infty}^{\infty}\big(\ee^{\theta t}g(\ee^t)\big)^2\,\dd t<\infty$ in the logarithmic variable $t=\log y$. The factor $\ee^{\theta t}$ raises the function $g(\ee^t)$ at one end of the real line and lowers it at the other. In other words, $\theta$ \emph{tilts} the function before its size at the two ends is measured. Increasing $\theta$ tightens the requirement as $t\uparrow\infty$ and loosens it as $t\downarrow-\infty$, while decreasing it does the opposite.} A measurable function $g:(0,\infty)\to\Rb$ is deemed tilted square integrable if
	\begin{equation}\label{eq:Lc}
		\|g\|_{\Lc_\theta}:=\Big(\int_0^\infty y^{2\theta-1}g(y)^2\,\dd y\Big)^{1/2}<\infty,
	\end{equation}
	where $\Lc_\theta$ denotes the set of all such functions.

	\noindent $(iii)$ We define $\Jc_\theta:=\PM+\Lc_\theta$, that is, the set of all functions $J:(0,\infty)\to\Rb$ that admit a decomposition
	\begin{equation}\label{eq:J-decomp}
		J=J_1+J_2,\qquad J_1\in\PM\quad\text{and}\quad J_2\in\Lc_\theta.
	\end{equation}
	We refer to $J_1$ and $J_2$ as the power-mixture and tilted square integrable components of $J$, respectively, and to the risk-aversion measure of $J_1$ as the risk-aversion measure of $J$.\qed
\end{definition}

The class $\Jc_\theta$ restricts a function only at the two ends of its domain. Loosely speaking, it consists of all functions that behave like a PMIM when $y$ approaches zero or infinity, in a sense that depends on the tilting parameter $\theta$. More precisely, at the two ends, a function in $\Jc_\theta$ is a PMIM up to a term $J_2$ that is dominated by the power $y^{-\theta}$, in the mean-square sense. Away from the two ends, it can be any square integrable function. Indeed, \eqref{eq:Lc} states that $\int_0^\infty\big(y^{\theta}J_2(y)\big)^2\,\dd y/y<\infty$, and the measure $\dd y/y$ has infinite mass near zero and near infinity but finite mass in between. Note that the constant $\gam_0$ in Definition~\ref{def:Jc} may differ from one PMIM to another.

The following lemma shows that the decomposition \eqref{eq:J-decomp} of a function in $\Jc_\theta$ is unique if $\theta$ is fixed, which is our first step toward the uniqueness of the solution of \eqref{eq:J-IntEq} in $\Jc_\theta$. It also ensures that the risk-aversion measure and the two components of $J$ in Definition~\ref{def:Jc} are well defined. The proof is in Appendix~\ref{app:Decomp}.

\begin{lemma}\label{lem:Decomp}
Fix a tilting parameter $\theta\in\Rb$. Then, every $J\in\Jc_\theta$ admits a unique decomposition \eqref{eq:J-decomp}, and its power-mixture component $J_1$ has a unique risk-aversion measure $m$.
\end{lemma}

The following example illustrates two points. Firstly, the uniqueness relies on the requirement in Definition~\ref{def:Jc} that the support of the risk-aversion measure be (strictly) bounded away from zero. Secondly, the decomposition depends on the tilting parameter, in that the risk-aversion measure and the two components of a function can be different for different values of $\theta$.
\begin{example}\label{ex:Decomp}
$(i)$ Let $J(y)=\sinh(2/y)-\sinh(1/y)$, $y>0$. If Definition~\ref{def:Jc} allowed $\gam_0=0$, then, for every $\theta<1$, $J$ would have the two distinct decompositions $J=J+0$ and $J(y)=\big(\cosh(2/y)-\cosh(1/y)\big)+\big(\ee^{-1/y}-\ee^{-2/y}\big)$, in which the first term on each right side is the power-mixture component. Indeed, $J(y)=\sum_{k=0}^\infty\frac{2^{2k+1}-1}{(2k+1)!}\,y^{-(2k+1)}$ and $\cosh(2/y)-\cosh(1/y)=\sum_{k=1}^\infty\frac{2^{2k}-1}{(2k)!}\,y^{-2k}$ are mixtures of powers with finite risk-aversion measures, supported on the discrete sets $\{1/(2k+1):k\ge0\}$ and $\{1/(2k):k\ge1\}$, respectively, and both supports accumulate at zero.\\[1ex]
$(ii)$ Let $J(y)=\log(1+1/y)$, $y>0$. Then, $J\in\Jc_\theta$ with $J_1\equiv0$ and $J_2=J$ for $\theta\in(0,1)$, and with $J_1(y)=1/y$ and $J_2(y)=\log(1+1/y)-1/y$ for $\theta\in(1,2)$.\qed
\end{example}

We now return to the solvability of the integral equation \eqref{eq:J-IntEq}. The main result of this section requires the following assumption on the datum $I$ and $Z$.

\begin{assumption}\label{asmp:IntEq}
	For a fixed tilting parameter $\theta\in\Rb$, the following hold.\\
	\noindent $(i)$ $I$ belongs to the class $\Jc_\theta$ of Definition~\ref{def:Jc}, that is, it admits the decomposition
	\begin{equation}\label{eq:I0-decomp}
		I=I_1+I_2,\quad
		I_1(y)=\int_0^\infty y^{-1/\gam}\,m(\dd \gam),\quad\text{and}\quad
		I_2\in\Lc_\theta,
	\end{equation}
	in which the risk-aversion measure $m$ is supported on $[\gam_0,\infty)$ for a constant $\gam_0>0$.

	\noindent $(ii)$ The pricing kernel $Z$ satisfies $\Eb[Z^{1-\theta}]<\infty$ and $\Eb[Z^{1-1/\gam_0}]<\infty$.\qed
\end{assumption}

Assumption~\ref{asmp:IntEq} is mild. Its condition on $I$ only requires this function to belong to the broad class $\Jc_\theta$. In particular, for every tilting parameter $\theta$, the condition holds for the powers $y^{-1/\gam}$, $\gam>0$, for any finite sum of such functions, and for any such sum plus a square integrable function with compact support in $(0,\infty)$. The condition requires no positivity or monotonicity, nor smoothness of $I$. The two moment conditions hold for any pricing kernel when $\theta\in[0,1]$ and $\gam_0\ge1$, since $\Eb[Z]=1$, and they hold for every $\theta\in\Rb$ and $\gam_0>0$ in the binomial and Black--Scholes models of Section~\ref{sec:Examples} (see Lemmas~\ref{lem:Binomial} and~\ref{lem:BS}).

We now state the main result of this section, in which the condition for existence is the so-called \emph{Picard condition} \eqref{eq:picard}. In its statement, $\Ft$ denotes the \emph{tilted Fourier transform} with tilting parameter $\theta$, given by
\begin{equation}\label{eq:Ft}
	\Ft\,g(\xi):=\int_0^\infty y^{\theta-1-\ii\xi}\,g(y)\,\dd y,\qquad\xi\in\Rb,
\end{equation}
for $g\in\Lc_\theta$. Substituting $y=\ee^t$, $\Ft g$ is then the Fourier transform of the square integrable function $t\mapsto\ee^{\theta t}g(\ee^t)$, understood in the sense of Plancherel's theorem; see Appendix~\ref{app:IntEq}. The quotients in \eqref{eq:picard} and \eqref{eq:J2} are well defined, since $\Eb[Z^{1-\theta+\ii\xi}]\ne0$ for almost every $\xi\in\Rb$ by Lemma~\ref{lem:SymbolNonzero} in Appendix~\ref{app:Aux}. Finally, a solution of \eqref{eq:J-IntEq} in $\Jc_\theta$ is required to satisfy the equation for almost every $y>0$, and uniqueness is understood in the same sense. The proof of the theorem is in Appendix~\ref{app:IntEq}.

\begin{theorem}\label{thm:IntEq}
Let $I$ and $Z$ satisfy Assumption~\ref{asmp:IntEq} for a tilting parameter $\theta\in\Rb$. Then, the integral equation \eqref{eq:J-IntEq} has at most one solution in $\Jc_\theta$, and a solution exists if and only if the Picard condition\footnote{The name originates from Picard's criterion \cite{Picard1910}, a condition of this type for the solvability of equations of the first kind with a compact operator; see \cite[Theorem~2.8]{EHN1996}. The operator on the left side of \eqref{eq:J-IntEq} is not compact, however. Thus, Picard's result does not apply, and the equivalence stated here has to be established directly.}
\begin{equation}\label{eq:picard}
	\int_{-\infty}^\infty\frac{|\Ft I_2(\xi)|^2}{\big|\Eb[Z^{1-\theta+\ii\xi}]\big|^2}\,\dd\xi<\infty
\end{equation}
holds. In this case, the solution is given by $J=J_1+J_2$ with the explicit power-mixture component 
\begin{equation}\label{eq:J1}
	J_1(y)=\int_0^\infty\frac{y^{-1/\gam}}{\Eb[Z^{1-1/\gam}]}\,m(\dd \gam),\quad y>0,
\end{equation}
and the tilted square integrable component $J_2$, which is the unique function in $\Lc_\theta$ satisfying
\begin{equation}\label{eq:J2}
	\Ft J_2(\xi)=\frac{\Ft I_2(\xi)}{\Eb[Z^{1-\theta+\ii\xi}]},\qquad\text{for almost every }\xi\in\Rb.
\end{equation}
\end{theorem}

Theorem~\ref{thm:IntEq} answers the two questions raised at the beginning of this section separately. Uniqueness requires nothing beyond the mild Assumption~\ref{asmp:IntEq}, whereas existence is equivalent to a single condition on $I$ and $F$, namely, the Picard condition \eqref{eq:picard}. This condition can be strict. For instance, by Lemma~\ref{lem:BS}, in the Black--Scholes model with market price of risk $\lam$, it reads $\int_{-\infty}^\infty\ee^{\lam^2\xi^2}|\Ft I_2(\xi)|^2\,\dd\xi<\infty$, which even an infinitely differentiable $I_2$ can fail. As discussed at the beginning of this section, such strictness is in the nature of the equation, and \eqref{eq:picard} is the precise threshold, necessary as well as sufficient.

Under the Picard condition, the solution $J$ belongs to the same class $\Jc_\theta$ as $I$. Its power-mixture component $J_1$ is given in closed form by \eqref{eq:J1}, in which the risk-aversion measure $m$ is rescaled by the moments $\Eb[Z^{1-1/\gam}]$, whereas its tilted square integrable component $J_2$ is only characterized through its tilted Fourier transform in \eqref{eq:J2}. Thus, both the regularity and the stability of the solution, which we address in Sections~\ref{sec:InverseMarginalSol} and~\ref{sec:Regular}, are essentially questions about $J_2$. It is this decomposition that makes the Fourier analysis viable, and, to the best of our knowledge, no earlier work uses it. Finally, the uniqueness in Theorem~\ref{thm:IntEq} is uniqueness within the class $\Jc_\theta$, and whether the choice of $\theta$ matters is the subject of Section~\ref{sec:Tilt}.

\section{Solution of the inverse investment problem (IIP)}\label{sec:InverseMarginalSol}

We now return to the setting of the inverse investment problem \eqref{eq:InvProblem}, in which $I=(V')^{-1}$ is the inverse marginal of the value function $V\in\Uc$. We first provide a sufficient condition on $I$ and $Z$ for the solution of \eqref{eq:J-IntEq} to be an inverse marginal as well; see Theorem~\ref{thm:InvMarg}. We then provide the solution of problem \eqref{eq:InvProblem} in Theorem~\ref{thm:InvProblem}, which is the main result of the paper.

Theorem~\ref{thm:IntEq} provides the solution $J=J_1+J_2$ of \eqref{eq:J-IntEq} only as an element of $\Jc_\theta$. Its component $J_1$ is explicit, smooth, and decreasing, whereas $J_2$ is determined only up to a null set and need not be monotone or even continuous. On the other hand, to be the inverse marginal of a function in $\Uc$, $J$ must be continuously differentiable with $J'<0$, $J(0^+)=\infty$, and $J(\infty)=0$. Of these requirements, the two limits follow from monotonicity alone, by Lemma~\ref{lem:Pointwise} in Appendix~\ref{app:InvMarg}. It suffices, therefore, to show that $J$ is, up to a null set, continuously differentiable with $J'<0$.

The monotonicity of $J$ is by no means automatic, as the solution does not inherit it from the datum $I$. By \eqref{eq:J1}, the PMIM structure of $I_1$ is carried over to $J_1$, which is again a decreasing PMIM. The component $I_2$, however, is carried over to $J_2$ through the division by $\Eb[Z^{1-\theta+\ii\xi}]$ in \eqref{eq:J2}, which magnifies the variations of $I_2$ and need not preserve their sign. Indeed, the left side of \eqref{eq:J-IntEq} averages $J$ over the dispersion of the pricing kernel, and averaging preserves monotonicity whereas undoing an average does not.

What is needed, therefore, is a condition that guarantees $J_2'<-J_1'$ on $(0,\infty)$, and it must be verifiable from the primitives $I$ and $Z$ rather than imposed on the solution $J$. The following theorem provides such a condition. Its conclusion is expressed through the operator $\Tc$ defined, for a differentiable function $g$ on $(0,\infty)$, by
\begin{equation}
	\Tc g(y):= -y\,g'(y),\quad y>0.\label{eq:Tc}
\end{equation}
Clearly, a differentiable function $J$ on $(0,\infty)$ satisfies $J'<0$ if and only if $\Tc J>0$. The proof of the theorem is in Appendix~\ref{app:InvMarg}.

\begin{theorem}\label{thm:InvMarg}
Assume that $I$ is the inverse marginal of a function in $\Uc$ and that Assumption~\ref{asmp:IntEq} and the Picard condition \eqref{eq:picard} hold, so that, by Theorem~\ref{thm:IntEq}, \eqref{eq:J-IntEq} has a unique solution $J=J_1+J_2$ in $\Jc_\theta$. Assume further that
\begin{equation}\label{eq:InvMargCond}
	\tau_2:=\frac{1}{2\pi}\int_{-\infty}^\infty\sqrt{\theta^2+\xi^2}\;\left|\frac{\Ft I_2(\xi)}{\Eb[Z^{1-\theta+\ii\xi}]}\right|\,\dd\xi
	<\inf_{y>0}\left\{\int_0^\infty\frac{y^{\theta-1/\gam}}{\gam\,\Eb[Z^{1-1/\gam}]}\,m(\dd\gam)\right\}=:\tau_1.
\end{equation}
Then, $J$ is the inverse marginal of a function in $\Uc$. Furthermore, it satisfies
\begin{equation}\label{eq:J-slope}
	\big|\Tc J(y)-\Tc J_1(y)\big|\le \tau_2\,y^{-\theta}\le\frac{\tau_2}{\tau_1}\,\Tc J_1(y),\qquad y>0,
\end{equation}
and, in particular, $\Tc J(y)\ge\big(1-\tfrac{\tau_2}{\tau_1}\big)\Tc J_1(y)>0$ for all $y>0$.
\end{theorem}

To interpret condition \eqref{eq:InvMargCond}, note that $\tau_1$ is the infimum of $\Tc J_1(y)/y^{-\theta}$ over $y>0$, and that $\tau_2$ is an upper bound for $|\Tc J_2(y)|/y^{-\theta}$, as shown in Appendix~\ref{app:InvMarg}. If $J=(U')^{-1}$ is the inverse marginal of a utility function $U\in\Uc$, then $\Tc J(y)=-U'\big(J(y)\big)/U''\big(J(y)\big)$ is the \emph{absolute risk tolerance} of $U$ at the wealth level $J(y)$. In these terms, $\tau_1$ is the smallest value of the risk tolerance carried by the power-mixture component $J_1$, measured against the power $y^{-\theta}$. In the same units, $\tau_2$ bounds the magnitude of $\Tc J_2=\Tc J-\Tc J_1$, that is, the amount by which the tilted square integrable component $J_2$ moves $\Tc J$ away from $\Tc J_1$. Thus, \eqref{eq:InvMargCond} says, in essence, that this amount stays below the smallest value $\tau_1$ of the risk tolerance carried by $J_1$.

Note also that condition \eqref{eq:InvMargCond} forces $0<\theta\le1/\gam_0$, in which $\gam_0$ is the constant in Assumption~\ref{asmp:IntEq}. Indeed, since $\tau_2\ge0$, we must have $\tau_1>0$. The latter holds only if $\theta>0$ and $m$ charges both $(0,1/\theta]$ and $[1/\theta,\infty)$. That is, $1/\theta$ must lie between two levels of risk aversion present in the mixture.

Bound \eqref{eq:J-slope} quantifies the margin by which the solution is an inverse marginal. It states that, at every level of wealth, the risk tolerance of the agent lies within the factor $1\pm\tau_2/\tau_1$ of the risk tolerance carried by $J_1$, and this margin grows with the slack between $\tau_2$ and $\tau_1$.

Condition \eqref{eq:InvMargCond} is, to the best of our knowledge, new in the literature. It is stated on the primitives $I$ and $Z$, it holds for a general pricing kernel, and it does not require $I$ to be a PMIM. In contrast, all existing conditions are available only in two special market models (that is, the binomial and Black--Scholes models) or only for PMIMs; see Remarks~\ref{rem:CompareAZZ} and~\ref{rem:CompareKallblad}. Furthermore, the key condition among the necessary and sufficient conditions of \cite[Theorem~3.3]{Kallblad2020} in the Black--Scholes model is imposed on the solution rather than on the primitives. We note that condition \eqref{eq:InvMargCond} is only sufficient.

With an inverse-marginal solution of the integral equation at hand, we now present the main result of the paper, namely, the solution of the inverse investment problem \eqref{eq:InvProblem}. The theorem holds for a general pricing kernel, and all of its conditions are verifiable from the primitives $I$ and $Z$. Note also that the optimal terminal wealth $X^*=J\big(V'(x)Z\big)$ is the same as in the classical investment problem in complete markets; see \cite[Theorem~2.0]{KramkovSchachermayer1999}. The proof is in Appendix~\ref{app:InvProblem}.

\begin{theorem}\label{thm:InvProblem}
Fix a tilting parameter $\theta\in\Rb$, and let the inverse marginal $I=(V')^{-1}$ of the value function $V\in\Uc$ and the pricing kernel $Z$ satisfy Assumption~\ref{asmp:IntEq}, the Picard condition \eqref{eq:picard}, and the regularity condition \eqref{eq:InvMargCond}. Let $J=J_1+J_2$ be the solution of \eqref{eq:J-IntEq} in $\Jc_\theta$, given by \eqref{eq:J1} and \eqref{eq:J2}, which is an inverse marginal by Theorem~\ref{thm:InvMarg}, and let $J^{-1}$ denote its inverse function. Then, the utility function
\begin{equation}\label{eq:InvProblemSol}
	U(x) = V(1)+\Eb\left[\int_{J(V'(1)Z)}^x J^{-1}(s)\,\dd s\right],\qquad x>0,
\end{equation}
is a solution of problem \eqref{eq:InvProblem} if
\begin{equation}\label{eq:FiniteUtilityCond}
	\int_0^\infty\frac{\Eb\big|Z^{1-1/\gam}-1\big|}{|\gam-1|}\,m(\dd\gam)<\infty,
\end{equation}
in which the integrand is understood as $\Eb|\log Z|$ at $\gam=1$, and $m$ is the risk-aversion measure of $I$ in Assumption~\ref{asmp:IntEq}. Furthermore, if \eqref{eq:FiniteUtilityCond} holds, then $U$ is the only solution of problem \eqref{eq:InvProblem} whose inverse marginal belongs to the class $\Jc_\theta$. In this case, $X^*=J\big(V'(x)Z\big)$ is the unique optimal terminal wealth in \eqref{eq:InvProblem} for each initial wealth $x>0$. If \eqref{eq:FiniteUtilityCond} fails, then problem \eqref{eq:InvProblem} has no solution whose inverse marginal belongs to $\Jc_\theta$.
\end{theorem}

All conditions of Theorem~\ref{thm:InvProblem} have already been discussed, except for \eqref{eq:FiniteUtilityCond}. As shown in Part 1 of the proof in Appendix~\ref{app:InvProblem}, this condition is equivalent to the finiteness of the expected utility $\Eb\big[U\big(J(V'(x)Z)\big)\big]$, which is not implied by the other conditions of the theorem. For instance, for $V(x)=\log x$ and $\theta=1$, all the conditions of the theorem hold except possibly \eqref{eq:FiniteUtilityCond}. Indeed, this condition reads $\Eb|\log Z|<\infty$ and fails for certain pricing kernels, such as $Z=\ee^{-Y}/\Eb[\ee^{-Y}]$ with $Y\ge0$ and $\Eb[Y]=\infty$. Condition \eqref{eq:FiniteUtilityCond} is mild, however. The following lemma provides two sufficient conditions for it, and each of them is easy to verify. The first one is the integrability of $\log Z$, which holds in the binomial and Black--Scholes models by Lemmas~\ref{lem:Binomial} and~\ref{lem:BS}.

\begin{lemma}\label{lem:FiniteUtility}
Under Assumption~\ref{asmp:IntEq}, condition \eqref{eq:FiniteUtilityCond} holds if either\\
\noindent$(i)$ $\Eb|\log Z|<\infty$, or\\
\noindent$(ii)$ $m([1-\eps,1+\eps])=0$ for some $\eps>0$.
\end{lemma}
\begin{proof}
Let $s:=1-1/\gam$ and $s_0:=1-1/\gam_0$, so that $|\gam-1|=\gam|s|$ and $s\in[s_0,1)$ for $\gam\ge\gam_0$. For $|\gam-1|\ge\del>0$, the integrand in \eqref{eq:FiniteUtilityCond} is at most $(\Eb[Z^{s_0}]+2)/\del$. Since $m$ is a finite measure, \eqref{eq:FiniteUtilityCond} holds under $(ii)$, by taking $\del=\eps$. Next, assume that $(i)$ holds. By the mean value theorem, $|z^{s}-1|\le|s|\,|\log z|\max\{1,z^{s}\}$ for $z>0$, so the integrand in \eqref{eq:FiniteUtilityCond} is at most $\gam^{-1}\,\Eb\big[|\log Z|\max\{1,Z^{s}\}\big]$. This bound is uniform for $\gam$ near $1$. Indeed, $|\log z|\max\{1,z^{s}\}\le|\log z|+z$ for $0\le s\le1/2$ and, if $s_0<0$, then $|\log z|\max\{1,z^{s}\}\le|\log z|+Cz^{s_0}$ for $s_0/2\le s<0$ and a constant $C>0$, while $\Eb[Z]=1$ and $\Eb[Z^{s_0}]<\infty$ by Assumption~\ref{asmp:IntEq}. Thus, the integrand is bounded on $[\gam_0,\infty)$ and \eqref{eq:FiniteUtilityCond} holds.
\end{proof}

Although Theorem~\ref{thm:InvProblem} provides the solution of the inverse investment problem, two issues remain to be addressed. Firstly, the solution \eqref{eq:InvProblemSol} is expressed through $J=J_1+J_2$, and the component $J_2$ is only characterized by its tilted Fourier transform in \eqref{eq:J2}. Computing it requires an analysis of the stability of the solution of the integral equation \eqref{eq:J-IntEq}, and thus of the solution \eqref{eq:InvProblemSol} of the inverse investment problem, which we carry out in the next section. Secondly, the uniqueness in Theorem~\ref{thm:InvProblem} holds only within the class $\Jc_\theta$, and Section~\ref{sec:Tilt} discusses whether the choice of the tilting parameter $\theta$ matters, and how it affects the solution.

\section{Instability and regularization of the integral equation (IE)}\label{sec:Regular}
Since the integral equation \eqref{eq:J-IntEq} is in general ill-posed, quantifying the stability of its solution is crucial for computations. This motivates us to examine whether a small perturbation in $I$ leads to a small perturbation in the solution $J$. The question essentially reduces to one about the component $J_2$ in \eqref{eq:J2}, since the component $J_1$ is given in closed form by \eqref{eq:J1} and poses no challenge. Indeed, a perturbation $h\in\Lc_\theta$ of $I$ only changes its component $I_2$, by the uniqueness of the decomposition in Lemma~\ref{lem:Decomp}. We introduce the notion of stability of $J_2$ in Definition~\ref{def:stable} and provide the necessary and sufficient condition for it in Proposition~\ref{prop:WellPosed}. For the unstable case, we provide a regularized solution, whose properties, convergence, and rate of convergence are established in Proposition~\ref{prop:Tikhonov} and Corollary~\ref{cor:SourceCondition}.

By Plancherel's theorem, the tilted Fourier transform $\Ft$ of \eqref{eq:Ft} has the inverse
\begin{equation}\label{eq:Ft-inverse}
	\Ft^{-1}G(y)=\frac{1}{2\pi}\int_{-\infty}^\infty y^{-\theta+\ii\xi}G(\xi)\,\dd\xi,
	\qquad\text{for almost every }y>0,
\end{equation}
for all $G\in L^2(\Rb)$; see Appendix~\ref{app:IntEq}. Applying it to \eqref{eq:J2} yields
\begin{equation}\label{eq:J2-inverse}
	J_2(y)=\frac{1}{2\pi}\int_{-\infty}^\infty y^{-\theta+\ii\xi}\,\frac{\Ft I_2(\xi)}{\Eb\big[Z^{1-\theta+\ii\xi}\big]}\,\dd\xi,\qquad\text{for almost every }y>0,
\end{equation}
in which the quotient belongs to $L^2(\Rb)$ by the Picard condition \eqref{eq:picard}.

The computational pitfall in \eqref{eq:J2-inverse} is the division by $\Eb[Z^{1-\theta+\ii\xi}]$. To calculate the integral numerically, one would replace $I_2$ with an approximation $I_2+h$, since $\Ft I_2$ itself has to be computed. At the frequencies $\xi$ at which the moment $\Eb[Z^{1-\theta+\ii\xi}]$ is small, the division magnifies the approximation error $h$. In particular, a datum $I_2+h$ close to $I_2$ can have a solution far from $J_2$, or no solution at all, namely, when the quotient $\Ft(I_2+h)/\Eb[Z^{1-\theta+\ii\xi}]$ falls outside $L^2(\Rb)$. Thus, \eqref{eq:J2-inverse} can serve as a computational method only if the approximations $I_2+h$ close to $I_2$ admit solutions and, furthermore, these solutions are close to $J_2$. This property is the subject of the following definition, in which closeness is measured by the norm $\|\cdot\|_{\Lc_\theta}$ of Definition~\ref{def:Jc}.
\begin{definition}\label{def:stable}
	We call the solution $J_2$ of \eqref{eq:J2} stable if there exists $r>0$ such that every datum $I_2+h$ with $h\in\Lc_\theta$ and $\|h\|_{\Lc_\theta}<r$ satisfies the Picard condition \eqref{eq:picard}, and if the corresponding solutions $J_2^h$ of \eqref{eq:J2} satisfy $\|J_2^h-J_2\|_{\Lc_\theta}\to0$ as $\|h\|_{\Lc_\theta}\to0$.\qed
\end{definition}

The first result is the necessary and sufficient condition for the stability of $J_2$. The condition involves only
the function
\begin{equation}\label{eq:symbol-def}
	\varphi_\theta(\xi):=\Eb\big[Z^{1-\theta+\ii\xi}\big],\qquad\xi\in\Rb,
\end{equation}
which is the denominator in \eqref{eq:J2-inverse} and is nonzero almost everywhere, as noted before Theorem~\ref{thm:IntEq}. The proof of the following proposition is in Appendix~\ref{app:WellPosed}.

\begin{proposition}\label{prop:WellPosed}
Let Assumption~\ref{asmp:IntEq} hold, and suppose that the Picard condition \eqref{eq:picard} is satisfied. Then, the solution component $J_2$ is stable if and only if $\varphi_\theta$ is bounded away from zero, that is, if and only if $\inf_{\xi\in\Rb}|\varphi_\theta(\xi)|>0$. In this case,
\begin{equation}\label{eq:Lipschitz}
	\|J_2^h-J_2\|_{\Lc_\theta}\le\frac{\|h\|_{\Lc_\theta}}{\inf_{\xi\in\Rb}|\varphi_\theta(\xi)|},\qquad h\in\Lc_\theta,
\end{equation}
where $J^h_2$ denotes the solution of \eqref{eq:J2} with $I_2+h$ in place of $I_2$.
\end{proposition}

Proposition~\ref{prop:WellPosed} provides a dichotomy. If $\varphi_\theta$ is bounded away from zero, then $J_2$ is stable and, by \eqref{eq:Lipschitz}, the division in \eqref{eq:J2-inverse} amplifies an error in $I_2$ by at most the factor $1/\inf_{\xi\in\Rb}|\varphi_\theta(\xi)|$. This is, for instance, the case in the binomial model for all but one value of the tilting parameter $\theta$; see Lemma~\ref{lem:Binomial}. Otherwise, $J_2$ is unstable and \eqref{eq:J2-inverse} cannot serve as a computational method, for the two reasons given before Definition~\ref{def:stable}. The unstable case is the more common side of the dichotomy. It includes any model in which $Z$ has a probability density $f$, such as in the Black--Scholes model; see Lemma~\ref{lem:BS}. Indeed, $\varphi_\theta$ is then the Fourier transform of the integrable function $s\mapsto\ee^{(2-\theta)s}f(\ee^s)$, so $\varphi_\theta(\xi)\to0$ as $|\xi|\uparrow\infty$ by the Riemann--Lebesgue lemma.

For the remainder of this section, we provide a remedy for computing the solution $J_2$ of \eqref{eq:J2} when it is unstable. We do so by replacing \eqref{eq:J2-inverse} with its \emph{regularized} version
\begin{equation}\label{eq:J2-reg}
	J_2^{(\al,h)}(y):=\frac{1}{2\pi}\int_{-\infty}^\infty y^{-\theta+\ii\xi}\,\frac{\overline{\varphi_\theta(\xi)}\,\Ft(I_2+h)(\xi)}{|\varphi_\theta(\xi)|^2+\al\,(1+\theta^2+\xi^2)}\,\dd\xi,\qquad y>0,
\end{equation}
in which $\al>0$ is the \emph{regularization parameter}, the bar denotes complex conjugation, and $h\in\Lc_\theta$ represents the error of the computation of $\Ft I_2$, as in Definition~\ref{def:stable}. Compared with \eqref{eq:J2-inverse}, the division by $\varphi_\theta(\xi)$ is replaced by the multiplication by $\overline{\varphi_\theta(\xi)}/\big(|\varphi_\theta(\xi)|^2+{\al(1+\theta^2+\xi^2)}\big)$. At the frequencies at which $|\varphi_\theta(\xi)|^2$ is large relative to ${\al(1+\theta^2+\xi^2)}$, this factor is essentially $1/\varphi_\theta(\xi)$, and nothing changes. At the remaining frequencies, the factor never exceeds $1/(2\sqrt{\al(1+\theta^2+\xi^2)})$, so the approximation error $h$ is no longer amplified without bound.

The following result provides the properties of the regularized solution $J_2^{(\al,h)}$, including its origin as the minimizer of a Tikhonov functional and a bound on its distance from $J_2$. In its statement, $\Tc$ denotes the operator introduced in \eqref{eq:Tc}, that is, $\Tc g(y)=-y\,g'(y)$. The proof is in Appendix~\ref{app:RegLemma}.
\begin{proposition}\label{prop:Tikhonov}
Let Assumption~\ref{asmp:IntEq} hold. For all $\al>0$ and $h\in\Lc_\theta$, the following statements hold.\\
\noindent $(i)$ The function $J_2^{(\al,h)}$ is the unique minimizer of the Tikhonov functional
\begin{equation}\label{eq:Tikhonov}
	g\mapsto \big\|\Eb[Zg(yZ)]-(I_2+h)\big\|_{\Lc_\theta}^2+\al\big(\|g\|_{\Lc_\theta}^2+\|\Tc g\|_{\Lc_\theta}^2\big),
\end{equation}
over all locally absolutely continuous $g\in\Lc_\theta$ with $\Tc g\in\Lc_\theta$.\\
\noindent $(ii)$ The integral in \eqref{eq:J2-reg} converges absolutely, the function $J_2^{(\al,h)}$ is continuously differentiable on $(0,\infty)$, and both $J_2^{(\al,h)}$ and $\Tc J_2^{(\al,h)}$ belong to $\Lc_\theta$.\\
\noindent $(iii)$ For every $h'\in\Lc_\theta$,
\begin{equation}\label{eq:Reg-Lipschitz}
	\big\|J_2^{(\al,h)}-J_2^{(\al,h')}\big\|_{\Lc_\theta}^2+\big\|\Tc J_2^{(\al,h)}-\Tc J_2^{(\al,h')}\big\|_{\Lc_\theta}^2\le\frac{\|h-h'\|_{\Lc_\theta}^2}{4\al}.
\end{equation}
\noindent $(iv)$ If the Picard condition \eqref{eq:picard} is satisfied, then the unique solution $J_2$ of \eqref{eq:J2} satisfies
\begin{equation}\label{eq:Reg-error}
	\big\|J_2^{(\al,h)}-J_2\big\|_{\Lc_\theta}\le\big\|J_2^{(\al,0)}-J_2\big\|_{\Lc_\theta}+\frac{\|h\|_{\Lc_\theta}}{2\sqrt{\al}},
\end{equation}
in which the term $\big\|J_2^{(\al,0)}-J_2\big\|_{\Lc_\theta}$ is nondecreasing in $\al$ and tends to zero as $\al\downarrow0$.
\end{proposition}

Statement $(i)$ identifies $J_2^{(\al,h)}$ as a \emph{Tikhonov regularization} \cite{Tikhonov1963a,Tikhonov1963b} of the integral equation for $J_2$ with the approximate datum $I_2+h$, that is, as its penalized least-squares solution, in which the penalty is on the size of the solution and of its weighted derivative, and $\al$ sets its weight. Statements $(ii)$ and $(iii)$ show that the regularized solution remedies the two failures of the inversion formula \eqref{eq:J2-inverse}. Firstly, $J_2^{(\al,h)}$ is well defined for every $h\in\Lc_\theta$, whether or not $I_2+h$ satisfies the Picard condition. Secondly, with $h'=0$, \eqref{eq:Reg-Lipschitz} shows that the error in $I_2$ is amplified by at most the factor $1/(2\sqrt{\al})$, for every pricing kernel $Z$, in contrast to the factor $1/\inf_{\xi\in\Rb}|\varphi_\theta(\xi)|$ in \eqref{eq:Lipschitz}. Statement $(iv)$ bounds the error of approximating $J_2$ by $J_2^{(\al,h)}$. The first term on the right side of \eqref{eq:Reg-error} is the \emph{regularization error}, the bias caused by regularizing the inversion formula, which is present even when $h=0$. The second term bounds the \emph{propagated error} caused by the data error $h$, by $(iii)$. The two terms move in opposite directions as $\al$ varies, so the choice of $\al$ should be tied to the size $\|h\|_{\Lc_\theta}$ of the error. Indeed, if $\al\downarrow0$ and $\|h\|_{\Lc_\theta}^2/\al\to0$ as $\|h\|_{\Lc_\theta}\to0$, then both terms vanish in the limit and, in turn, $J_2^{(\al,h)}\to J_2$ in $\Lc_\theta$.

Proposition~\ref{prop:Tikhonov} yields the convergence of $J_2^{(\al,h)}$ to $J_2$, but not a rate of convergence. The following result provides a rate under an additional condition on $I_2$. The proof is in Appendix~\ref{app:SourceCond}.

\begin{corollary}\label{cor:SourceCondition}
Let Assumption~\ref{asmp:IntEq} and the Picard condition \eqref{eq:picard} hold, and assume that
\begin{equation}\label{eq:SourceCond}
	S:=\bigg(\frac{1}{2\pi}\int_{-\infty}^\infty(1+\theta^2+\xi^2)\,\frac{|\Ft I_2(\xi)|^2}{|\varphi_\theta(\xi)|^4}\,\dd\xi\bigg)^{1/2}\in(0,\infty).
\end{equation}
Then, for every nonzero $h\in\Lc_\theta$ and the choice $\al_0:=\|h\|_{\Lc_\theta}/S$, the following error bound holds
\begin{equation}\label{eq:Rate-SourceCond}
	\big\|J_2^{(\al_0,h)}-J_2\big\|_{\Lc_\theta}\le\sqrt{S\,\|h\|_{\Lc_\theta}}.
\end{equation}
\end{corollary}

Condition \eqref{eq:SourceCond} is an example of what is known as a \emph{source condition} in the theory of ill-posed problems. For linear ill-posed problems, which include \eqref{eq:J2} in the unstable case, no rate of convergence holds for all data for which the solution exists, independently of the regularization method, see \cite[Proposition~3.11]{EHN1996}, and a source condition is an additional condition on the data under which a rate can be guaranteed. Accordingly, condition \eqref{eq:SourceCond} is stronger than the Picard condition \eqref{eq:picard}. Indeed, the Picard condition requires $\Ft I_2$ to decay at least as fast as $\varphi_\theta$, whereas \eqref{eq:SourceCond} requires it to decay faster than $\varphi_\theta^2$. The choice $\al_0$ balances the regularization error, which is at most $\frac{\sqrt{\al}}{2}S$ under \eqref{eq:SourceCond}, and the propagated error. Note also that bound \eqref{eq:Rate-SourceCond} is proportional only to the square root of $\|h\|_{\Lc_\theta}$, whereas, in the stable case, bound \eqref{eq:Lipschitz} is proportional to $\|h\|_{\Lc_\theta}$. Thus, regularization restores the convergence that the inversion formula \eqref{eq:J2-inverse} loses in the unstable case, but at a slower rate.

\section{The role of the tilting parameter}\label{sec:Tilt}
In this section, we return to the inverse investment problem \eqref{eq:InvProblem} and investigate if the choice of the tilting parameter $\theta$ matters, specifically, whether two tilting parameters for which the conditions of Theorem~\ref{thm:InvProblem} hold can lead to two different utility functions that solve it. Note that, in such a case, the integral equation \eqref{eq:J-IntEq} has infinitely many inverse-marginal solutions, since a convex combination of two of them is again one, and each tilting parameter singles out one of them.

In Example~\ref{ex:TiltBinomial}, we show that this \emph{tilt dependence} can happen. We then provide, in Proposition~\ref{prop:TiltIndep}, a sufficient condition on $Z$ alone under which two different tilting parameters lead to the same solution. Finally, Corollary~\ref{cor:TiltLevy} shows that a large class of models, those in which $\log Z$ is infinitely divisible, satisfies this condition. Thus, the tilt-dependence phenomenon in Example~\ref{ex:TiltBinomial} is a pathology rather than the norm.

In the following example, the two tilting parameters have the same decomposition \eqref{eq:I0-decomp} of $I$, so the inverse marginals of the two solutions have the same component $J_1$ in \eqref{eq:J1} and differ only in the component $J_2$.

\begin{example}\label{ex:TiltBinomial}
Consider a binomial model with $\Pb(Z=3/2)=\Pb(Z=1/2)=1/2$, and let $I=I_1+I_2$ with $I_1(y)=y^{-2}+y^{-1/2}$ and $I_2(y)=\eps\cos(\pi\log_3y)/\big((1+y)(1+3y)\big)$, $y>0$, in which $\eps>0$. Fix the tilting parameters $\theta'=3/4$ and $\theta''=3/2$. For $\eps$ small enough (a numerical check verifies that $\eps\le 0.3$ will suffice), $I$ is the inverse marginal of a function $V\in\Uc$, and the conditions of Theorem~\ref{thm:InvProblem} hold for both tilting parameters with $m=\del_{1/2}+\del_{2}$. Thus, each tilting parameter leads to a solution of problem \eqref{eq:InvProblem}, with the inverse marginals $J^{\theta'}\in\Jc_{\theta'}$ and $J^{\theta''}\in\Jc_{\theta''}$. These two solutions are different, however. Indeed, direct substitution in \eqref{eq:J-IntEq} shows that
\begin{equation*}
	J^{\theta'}(y)=J_1(y)+\frac{2y}{1+2y}\,\eps D(y)\quad\text{and}\quad J^{\theta''}(y)=J_1(y)-\frac{1}{1+2y}\,\eps D(y),\qquad y>0,
\end{equation*}
in which $J_1(y)=\frac34\,y^{-2}+(\sqrt{6}-\sqrt{2})\,y^{-1/2}$ by \eqref{eq:J1} and $D(y):=y^{-1}\cos\big(\pi\log_3(2y/3)\big)$. Thus, the two inverse marginals differ by the oscillatory term $\eps D$. This term solves the homogeneous equation $\Eb[Z J(yZ)]=0$, which is the nonuniqueness exhibited in \cite[Example~6.1]{AZZ20} for the binomial model.\qed
\end{example}

The following proposition provides a sufficient condition, on the distribution of $Z$ alone, under which the choice of the tilting parameter within a range does not matter. The proof is in Appendix~\ref{app:TiltIndep}.

\begin{proposition}\label{prop:TiltIndep}
Let $\theta'<\theta''$ be two tilting parameters for which $I$ has the same decomposition \eqref{eq:I0-decomp}, that is, the same risk-aversion measure $m$, and for which the conditions of Theorem~\ref{thm:InvProblem} hold. Assume further that there exist constants $c>0$ and $C\ge0$ such that
\begin{equation}\label{eq:SymbolBound}
	\big|\Eb\big[Z^{1-\theta+\ii\xi}\big]\big|\ \ge\ c\,\ee^{-C\xi^2},\qquad \xi\in\Rb,\quad\theta\in[\theta',\theta''].
\end{equation}
Then, for every $\theta\in[\theta',\theta'']$, $I$ has the same decomposition \eqref{eq:I0-decomp}, the conditions of Theorem~\ref{thm:IntEq} hold, and \eqref{eq:J-IntEq} has the same inverse-marginal solution $J$ in $\Jc_\theta$. In particular, the two tilting parameters lead to the same solution \eqref{eq:InvProblemSol} of problem \eqref{eq:InvProblem}.
\end{proposition}

Proposition~\ref{prop:TiltIndep} serves as a \emph{diagnostic tool}, in that, when condition \eqref{eq:SymbolBound} holds, any tilting parameter in the range can be used. Note also that the decomposition of $I$ can change with the tilting parameter, as in Example~\ref{ex:Decomp}$(ii)$. In such a case, Proposition~\ref{prop:TiltIndep} applies separately to each range of tilting parameters with a common decomposition. Finally, note that Proposition~\ref{prop:TiltIndep} does not apply to Example~\ref{ex:TiltBinomial}, in which condition \eqref{eq:SymbolBound} fails by Lemma~\ref{lem:Binomial}.

The following result shows that the condition of Proposition~\ref{prop:TiltIndep} holds whenever the logarithm $\log Z$ of the pricing kernel is infinitely divisible, as in the Black--Scholes model. Recall that a random variable is \emph{infinitely divisible} if, for every integer $n\ge1$, it has the same distribution as the sum of $n$ independent and identically distributed random variables; see \cite[Definition~7.1]{Sato1999}. The proof is in Appendix~\ref{app:TiltLevy}.

\begin{corollary}\label{cor:TiltLevy}
Suppose that $\log Z$ is infinitely divisible. Then, any two tilting parameters for which $I$ has the same decomposition \eqref{eq:I0-decomp} and, furthermore, the conditions of Theorem~\ref{thm:InvProblem} hold, lead to the same solution \eqref{eq:InvProblemSol} of problem \eqref{eq:InvProblem}.
\end{corollary}

\section{The inverse investment problem in two benchmark models}\label{sec:Examples}

We illustrate our results in two benchmark models, namely, the binomial and Black--Scholes models. For each model, a lemma checks the assumptions in Sections~\ref{sec:IntEq}--\ref{sec:Tilt}, and we then derive the solution of problem \eqref{eq:InvProblem}. In doing so, we recover the solutions of \cite{AZZ20} and \cite{Kallblad2020}, respectively. Each subsection ends with a remark on how its results go beyond the existing ones. Throughout this section, $I=(V')^{-1}$ is the inverse marginal of the value function $V\in\Uc$, as in problem \eqref{eq:InvProblem}.

\subsection{The binomial model}\label{sec:Binomial}
We first recall the single-period binomial model of \cite{AZZ20}, in which the discounted return of the risky asset takes one of two values, and $p$ and $q$ denote the physical and the risk neutral probabilities of the upward move, with $p,q\in(0,1)$ and $p\ne q$. Then, the pricing kernel $Z$ takes the values $z_u:=q/p$ and $z_d:=(1-q)/(1-p)$ with probabilities
\begin{equation}\label{eq:Z_binomial}
	\Pb(Z=z_u)=1-\Pb(Z=z_d)=p.
\end{equation}
The integral equation \eqref{eq:J-IntEq} reduces to the functional equation
\begin{equation}\label{eq:Bin-IntEq}
	q\,J(z_u y)+(1-q)\,J(z_d y)=I(y),\qquad y>0.
\end{equation}
The following lemma checks the assumptions in Sections~\ref{sec:IntEq}--\ref{sec:Tilt}. In its statement, we use the notations
\begin{equation}\label{eq:CriticalTilt}
	\theta_0:=\frac{\log\frac{q}{1-q}}{\log\frac{q}{1-q}-\log\frac{p}{1-p}},\quad
	a_\theta:=p\,z_u^{1-\theta},\quad\text{and}\quad b_\theta:=(1-p)\,z_d^{1-\theta}.
\end{equation}
\begin{lemma}\label{lem:Binomial}
	In the binomial model \eqref{eq:Z_binomial}, Assumption~\ref{asmp:IntEq}, the Picard condition \eqref{eq:picard}, the integrability condition \eqref{eq:FiniteUtilityCond}, and the stability condition $\inf_{\xi\in\Rb}|\varphi_\theta(\xi)|>0$ of Proposition~\ref{prop:WellPosed} hold for all $\theta\ne\theta_0$ and $I\in\Jc_\theta$. If, in addition,
	\begin{equation}\label{eq:Bin-InvMargCond}
		\frac{1}{2\pi}\int_{-\infty}^\infty\sqrt{\theta^2+\xi^2}\;\big|\Ft I_2(\xi)\big|\,\dd\xi<|a_\theta-b_\theta|\,\inf_{y>0}\int_0^\infty\frac{y^{\theta-1/\gam}}{\gam\,(a_{1/\gam}+b_{1/\gam})}\,m(\dd\gam),
	\end{equation}
	then the regularity condition \eqref{eq:InvMargCond} holds. Finally, for all $\theta'<\theta''$, the tilt-independence condition \eqref{eq:SymbolBound} holds (with $C=0$) if and only if $\theta_0\notin[\theta',\theta'']$.
\end{lemma}
\begin{proof}
	Since $Z$ takes only two values, all of its moments and $\Eb|\log Z|$ are finite. Thus, Assumption~\ref{asmp:IntEq} holds for all $\theta\in\Rb$ and $I\in\Jc_\theta$, and so does \eqref{eq:FiniteUtilityCond}, by Lemma~\ref{lem:FiniteUtility}$(i)$. Next, we have that $\varphi_\theta(\xi)=\Eb[Z^{1-\theta+\ii\xi}]$ of \eqref{eq:symbol-def} satisfies
	\begin{equation}\label{eq:LatticeSymbol}
		|\varphi_\theta(\xi)|=\big|a_\theta\,z_u^{\ii\xi}+b_\theta\,z_d^{\ii\xi}\big|=\big|a_\theta+b_\theta\,(z_d/z_u)^{\ii\xi}\big|\ge|a_\theta-b_\theta|,\qquad\xi\in\Rb.
	\end{equation}
	Note that $a_\theta=b_\theta$ if and only if $\theta=\theta_0$, since $a_\theta/b_\theta=\big(\frac{p}{1-p}\big)^{\theta}\big(\frac{q}{1-q}\big)^{1-\theta}$. Thus, for $\theta\ne\theta_0$, the function $\varphi_\theta$ is bounded away from zero, and \eqref{eq:picard} holds since $\Ft I_2\in L^2(\Rb)$. Furthermore, \eqref{eq:Bin-InvMargCond} then implies \eqref{eq:InvMargCond}, by \eqref{eq:LatticeSymbol} and $\Eb[Z^{1-1/\gam}]=a_{1/\gam}+b_{1/\gam}$. Finally, if $\theta_0\notin[\theta',\theta'']$, then \eqref{eq:SymbolBound} holds with $C=0$ and $c=\min_{\theta\in[\theta',\theta'']}|a_\theta-b_\theta|>0$. Otherwise, \eqref{eq:SymbolBound} fails, since $\varphi_{\theta_0}(\xi)=0$ at $\xi=\pi/\log(z_d/z_u)$, by \eqref{eq:LatticeSymbol}.
\end{proof}

Consider a tilting parameter $\theta\ne\theta_0$ and $I\in\Jc_\theta$ satisfying \eqref{eq:Bin-InvMargCond}. By Lemma~\ref{lem:Binomial} and Theorems~\ref{thm:IntEq} and~\ref{thm:InvMarg}, the functional equation \eqref{eq:Bin-IntEq} has a unique solution $J=J_1+J_2$ in $\Jc_\theta$, and this solution is an inverse marginal. By \eqref{eq:J1}, its power-mixture component is $J_1(y)=\int_0^\infty y^{-1/\gam}/(a_{1/\gam}+b_{1/\gam})\,m(\dd\gam)$. Its tilted square integrable component $J_2$ is stable by Proposition~\ref{prop:WellPosed}, so no regularization is needed, and the inversion formula \eqref{eq:J2-inverse} can even be evaluated in closed form. Indeed, expanding the reciprocal of $\Eb[Z^{1-\theta+\ii\xi}]=a_\theta z_u^{\ii\xi}+b_\theta z_d^{\ii\xi}$ in a geometric series and inverting the transform term by term yields, for almost every $y>0$,
\begin{equation}\label{eq:Bin-Series}
	J_2(y)=
	\begin{dcases}
		\frac{1}{q}\sum_{k=0}^\infty\Big(-\frac{1-q}{q}\Big)^k\,I_2\Big(\frac{z_d^k}{z_u^{k+1}}\,y\Big),&\text{if }a_\theta>b_\theta,\\
		\frac{1}{1-q}\sum_{k=0}^\infty\Big(-\frac{q}{1-q}\Big)^k\,I_2\Big(\frac{z_u^k}{z_d^{k+1}}\,y\Big),&\text{if }a_\theta<b_\theta,
	\end{dcases}
\end{equation}
in which the series converges in $\Lc_\theta$ in each case. These are the series solutions of \cite[Theorem~6.3]{AZZ20}, applied to $I_2$ in place of $I$. Finally, by Theorem~\ref{thm:InvProblem}, the only solution of problem \eqref{eq:InvProblem} whose inverse marginal belongs to $\Jc_\theta$ is the utility function $U$ in \eqref{eq:InvProblemSol}, namely,
\begin{equation*}
	U(x)=V(1)+p\int_{J(V'(1)z_u)}^x J^{-1}(s)\,\dd s+(1-p)\int_{J(V'(1)z_d)}^x J^{-1}(s)\,\dd s,\qquad x>0.
\end{equation*}
For a given decomposition \eqref{eq:I0-decomp} of $I$, the choice of the tilting parameter matters only through the side of $\theta_0$ on which it lies. Indeed, by Lemma~\ref{lem:Binomial} and Proposition~\ref{prop:TiltIndep}, the tilting parameters on the same side of $\theta_0$ lead to the same solution of problem \eqref{eq:InvProblem}. Thus, at most two solutions arise, one for $\theta<\theta_0$ and one for $\theta>\theta_0$. If the two coincide, then the choice of the tilting parameter does not matter. Otherwise, \eqref{eq:Bin-IntEq} has infinitely many inverse-marginal solutions, and each tilting parameter singles out one of the two, as in Example~\ref{ex:TiltBinomial}, where $p=1/2$, $q=3/4$, and $\theta'<\theta_0=1<\theta''$.

With $m$ independent and identical trading periods, as in \cite{LiangStrubWang2023}, every moment of $Z$ is the $m$-th power of its single-period value. Thus, the above results hold with $|a_\theta-b_\theta|$ and $a_{1/\gam}+b_{1/\gam}$ replaced by their $m$-th powers and \eqref{eq:Bin-Series} applied $m$ times. We omit the details.

We end this subsection by comparing our findings with those of \cite{AZZ20}.
\begin{remark}\label{rem:CompareAZZ}
	The results above go beyond those of \cite{AZZ20} in three respects. Firstly, the series solutions of \cite[Theorem~6.3]{AZZ20}, which are stated and verified therein, are derived here from the general inversion formula \eqref{eq:J2-inverse}. Secondly, Theorem~\ref{thm:InvProblem} applies to data that the conditions of \cite[Theorem~6.3]{AZZ20} exclude, such as finite sums of powers with exponents on both sides of $\theta_0$. Thirdly, when equation \eqref{eq:Bin-IntEq} has many inverse-marginal solutions, a case that is not covered by \cite[Theorem~6.3]{AZZ20}, we provide a way to select one of them through the choice of the tilting parameter, as in Example~\ref{ex:TiltBinomial}. How to select a solution in this case is left as an open question therein.\qed
\end{remark}

\subsection{The Black--Scholes model}\label{sec:BS}
We consider the Black--Scholes model with market price of risk $\lam\ne0$, in which $Z=\exp\big(-\lam B_1-\lam^2/2\big)$ for a standard Brownian motion $B$. Thus, $\log Z$ is normally distributed with mean $-\lam^2/2$ and variance $\lam^2$, and the integral equation \eqref{eq:J-IntEq} becomes
\begin{equation}\label{eq:BS-IntEq}
	\frac{1}{\sqrt{2\pi}}\int_{-\infty}^\infty J\big(\ee^{\lam\eta+\lam^2/2}\,y\big)\,\ee^{-\eta^2/2}\,\dd\eta=I(y),\qquad y>0.
\end{equation}
That is, in the logarithmic variable, averaging over the pricing kernel is a convolution with a Gaussian density of variance $\lam^2$. The following lemma checks the assumptions in Sections~\ref{sec:IntEq}--\ref{sec:Tilt}. In its statement, we use the moments $\Eb[Z^{w}]=\exp\big(\lam^2w(w-1)/2\big)$, for any complex number $w$.
\begin{lemma}\label{lem:BS}
	In the Black--Scholes model, Assumption~\ref{asmp:IntEq} and the integrability condition \eqref{eq:FiniteUtilityCond} hold for all $\theta\in\Rb$ and $I\in\Jc_\theta$, whereas the stability condition of Proposition~\ref{prop:WellPosed}, namely, $\inf_{\xi\in\Rb}|\varphi_\theta(\xi)|>0$, fails. For such $\theta$ and $I$, the Picard condition \eqref{eq:picard} holds if and only if
	\begin{equation}\label{eq:picard-BS}
		\int_{-\infty}^\infty\ee^{\lam^2\xi^2}\,\big|\Ft I_2(\xi)\big|^2\,\dd\xi<\infty,
	\end{equation}
	and the regularity condition \eqref{eq:InvMargCond} holds if and only if
	\begin{equation}\label{eq:BS-InvMargCond}
		\frac{1}{2\pi}\int_{-\infty}^\infty\sqrt{\theta^2+\xi^2}\;\ee^{\lam^2\xi^2/2}\,\big|\Ft I_2(\xi)\big|\,\dd\xi<\Eb\big[Z^{1-\theta}\big]\inf_{y>0}\int_0^\infty\frac{y^{\theta-1/\gam}}{\gam\,\Eb[Z^{1-1/\gam}]}\,m(\dd\gam).
	\end{equation}
	Furthermore, the source condition \eqref{eq:SourceCond} holds if and only if $I_2\not\equiv0$ and $(1+\xi^2)\,\ee^{2\lam^2\xi^2}\,|\Ft I_2(\xi)|^2$ is integrable over $\Rb$. Finally, the tilt-independence condition \eqref{eq:SymbolBound} holds (with $C=\lam^2/2$) for all $\theta'<\theta''$.
\end{lemma}
\begin{proof}
	Since $\log Z$ is normally distributed, all moments of $Z$ and $\Eb|\log Z|$ are finite. Thus, Assumption~\ref{asmp:IntEq} holds for all $\theta\in\Rb$ and $I\in\Jc_\theta$, and so does \eqref{eq:FiniteUtilityCond}, by Lemma~\ref{lem:FiniteUtility}$(i)$. Next, $\varphi_\theta(\xi)=\Eb[Z^{1-\theta+\ii\xi}]$ of \eqref{eq:symbol-def} is given by
	\begin{equation}\label{eq:BS-symbol}
		\varphi_\theta(\xi)=\Eb\big[Z^{1-\theta}\big]\exp\Big(-\frac{\lam^2}{2}\,\xi^2+\ii\lam^2\big(\tfrac{1}{2}-\theta\big)\xi\Big),\qquad\xi\in\Rb.
	\end{equation}
	Thus, $|\varphi_\theta(\xi)|=\Eb[Z^{1-\theta}]\,\ee^{-\lam^2\xi^2/2}$, which tends to zero as $|\xi|\uparrow\infty$, so the stability condition fails. Substituting it into \eqref{eq:picard}, \eqref{eq:InvMargCond}, and \eqref{eq:SourceCond} yields the three equivalences. Finally, \eqref{eq:SymbolBound} holds with $C=\lam^2/2$ and $c=\min_{\theta\in[\theta',\theta'']}\Eb[Z^{1-\theta}]>0$.
\end{proof}

Consider a tilting parameter $\theta$ and $I\in\Jc_\theta$ satisfying conditions \eqref{eq:picard-BS} and \eqref{eq:BS-InvMargCond}. By Lemma~\ref{lem:BS} and Theorems~\ref{thm:IntEq} and~\ref{thm:InvMarg}, the integral equation \eqref{eq:BS-IntEq} has a unique solution $J=J_1+J_2$ in $\Jc_\theta$, and this solution is an inverse marginal. By \eqref{eq:J1}, its power-mixture component is $J_1(y)=\int_0^\infty y^{-1/\gam}\,\ee^{\lam^2(\gam-1)/(2\gam^2)}\,m(\dd\gam)$. Its tilted square integrable component $J_2$ is unstable by Proposition~\ref{prop:WellPosed}, so the inversion formula \eqref{eq:J2-inverse} is to be replaced by the regularized solution \eqref{eq:J2-reg}, which reads
\begin{equation}\label{eq:BS-reg}
	J_2^{(\al,h)}(y)=\frac{1}{2\pi}\int_{-\infty}^\infty y^{-\theta+\ii\xi}\,\frac{\overline{\varphi_\theta(\xi)}\,\Ft(I_2+h)(\xi)}{\Eb[Z^{1-\theta}]^2\,\ee^{-\lam^2\xi^2}+\al\,(1+\theta^2+\xi^2)}\,\dd\xi,\qquad y>0,
\end{equation}
in which $\varphi_\theta(\xi)=\Eb[Z^{1-\theta+\ii\xi}]$ is given by \eqref{eq:BS-symbol}. By Proposition~\ref{prop:Tikhonov}, $J_2^{(\al,h)}$ converges to $J_2$ in $\Lc_\theta$ as $\|h\|_{\Lc_\theta}\to0$, provided that $\al\downarrow0$ and $\|h\|_{\Lc_\theta}^2/\al\to0$, and Corollary~\ref{cor:SourceCondition} provides a rate of convergence under the source condition. Finally, by Theorem~\ref{thm:InvProblem}, the only solution of problem \eqref{eq:InvProblem} whose inverse marginal belongs to $\Jc_\theta$ is the utility function $U$ in \eqref{eq:InvProblemSol}. For a given decomposition \eqref{eq:I0-decomp} of $I$, the choice of the tilting parameter does not matter here, in contrast to the binomial model. Indeed, by Lemma~\ref{lem:BS} and Proposition~\ref{prop:TiltIndep}, all tilting parameters lead to the same solution of problem \eqref{eq:InvProblem}. We end this subsection by comparing these results with \cite{Kallblad2020}.
\begin{remark}\label{rem:CompareKallblad}
	In \cite{Kallblad2020}, the Gaussian convolution in \eqref{eq:BS-IntEq} is inverted by solving the heat equation backward, and here by the inversion formula \eqref{eq:J2-inverse}. The results above go beyond those therein in two respects. Firstly, the regularity condition \eqref{eq:BS-InvMargCond} is stated on $I$, whereas its counterpart among the necessary and sufficient conditions of \cite[Theorem~3.3]{Kallblad2020} is a requirement on the solution, namely, the nonnegativity of the function obtained from $I$ by solving the heat equation backward. Secondly, the regularized solution \eqref{eq:BS-reg} provides a remedy for the instability of the inversion, which is only noted therein.\qed
\end{remark}

\printbibliography

\appendix

\section{Proofs in Section~\ref{sec:IntEq}}\label{app:proofs}

\subsection{Proof of Lemma~\ref{lem:Decomp}}\label{app:Decomp}
Let $J\in\Jc_\theta$ have two decompositions as in \eqref{eq:J-decomp}, with risk-aversion measures $m$ and $m'$ and tilted square integrable components $J_2$ and $J_2'$. Without loss of generality, $m$ and $m'$ are both supported on $[\gam_0,\infty)$ for the same $\gam_0>0$. It suffices to show that $m=m'$, since this also implies $J_2=J_2'$. Let $\nu$ be the image of the finite signed measure $m-m'$ under the injective map $\gam\mapsto1/\gam-\theta$, which is supported on $[-\tau,\tau]$ with $\tau:=\max\{|\theta|,|1/\gam_0-\theta|\}$, and define the entire function
\begin{equation}\label{eq:D}
	D(z):=\int_{-\tau}^\tau\ee^{-uz}\,\nu(\dd u),\qquad z\in\mathds{C}.
\end{equation}
Then, $|D(z)|\le|\nu|(\Rb)\,\ee^{\tau\lvert\operatorname{Re} z\rvert}$, so $D$ is of exponential type and bounded on the imaginary axis. Furthermore, $D(t)=\ee^{\theta t}\big(J_2'-J_2\big)(\ee^t)$ for $t\in\Rb$, by the two decompositions of $J$, so that $\int_{\Rb}D(t)^2\,\dd t=\int_0^\infty y^{2\theta-1}\big(J_2'(y)-J_2(y)\big)^2\,\dd y<\infty$ by Definition~\ref{def:Jc}. By the Paley--Wiener theorem, see \cite[Theorem~19.3]{Rudin1987}, there exists $h\in L^2(-\tau,\tau)$ such that $D(z)=\int_{-\tau}^\tau h(w)\,\ee^{\ii wz}\,\dd w$ for all $z$, so $D$ is bounded on the real axis as well.

Next, we show that $D$ is bounded on each of the four closed quadrants. For the first quadrant, consider the function $g(w):=D\big(\exp(w/2+\ii\pi/4)\big)$ on the closed strip $\{w:\lvert\operatorname{Im} w\rvert\le\pi/2\}$, whose two boundary lines are mapped onto the positive real and the positive imaginary half-axes. The function $g$ is continuous on the closed strip, holomorphic in its interior, bounded on its boundary, and satisfies $|g(w)|\le|\nu|(\Rb)\exp\big(\tau\ee^{\lvert\operatorname{Re} w\rvert/2}\big)$. Thus, $g$ is bounded on the strip by the Phragm\'en--Lindel\"of theorem, see \cite[Theorem~12.9]{Rudin1987}, applied to a constant multiple of $g$ with $\alpha=1/2$. The other three quadrants follow by applying the same argument to $D(\ii z)$, $D(-z)$, and $D(-\ii z)$. Hence, $D$ is a bounded entire function. By Liouville's theorem, see \cite[Theorem~10.23]{Rudin1987}, $D$ is constant, and the constant is zero since $D\in L^2(\Rb)$. Then, differentiating \eqref{eq:D} repeatedly at $z=0$ yields $\int_{-\tau}^\tau u^n\,\nu(\dd u)=0$ for every $n\ge0$. Thus, $\int_{-\tau}^\tau f\,\dd\nu=0$ for every continuous function $f$ on $[-\tau,\tau]$ by the Weierstrass approximation theorem, and $\nu=0$ by the uniqueness part of the Riesz representation theorem; see \cite[Theorem~6.19]{Rudin1987}. Since $\gam\mapsto1/\gam-\theta$ is injective, we obtain $m=m'$.

\subsection{Proof of Theorem~\ref{thm:IntEq}}\label{app:IntEq}
Throughout the proof, we use the notation of Assumption~\ref{asmp:IntEq} and write
\begin{equation}\label{eq:Kc}
	\Kc g(y):=\int_0^\infty z\,g(yz)\,\dd F(z),\qquad y>0,
\end{equation}
for any function $g$ for which the integral converges, so that \eqref{eq:J-IntEq} reads $\Kc J=I$. For a function $g:(0,\infty)\to\Rb$, we define its \emph{tilted version} by
\begin{equation}\label{eq:tilt}
	\tilde{g}(t):=\ee^{\theta t}g(\ee^t),\quad t\in\Rb,\quad\text{so that}\quad\|\tilde{g}\|_{L^2}^2=\int_0^\infty y^{2\theta-1}g(y)^2\,\dd y,
\end{equation}
with $g\in\Lc_\theta$ if and only if $\tilde{g}\in L^2(\Rb)$. For every $g\in\Lc_\theta$, setting $y=\ee^t$ in \eqref{eq:Ft} gives
\begin{equation}\label{eq:Fourier}
	\Ft g(\xi)=\wh{\tilde{g}}(\xi)=\int_{\Rb}\ee^{-\ii\xi t}\,\tilde{g}(t)\,\dd t,\qquad\xi\in\Rb,
\end{equation}
in which $\wh{\tilde{g}}$ denotes the Fourier transform of $\tilde{g}$ in the sense of Plancherel's theorem; see \cite[Theorem~5.3]{LiebLoss2001}. In particular, $\Ft g$ is well defined and square integrable for every $g\in\Lc_\theta$, as stated before Theorem~\ref{thm:IntEq}. These definitions extend verbatim to complex-valued functions $g$. Then, by Plancherel's theorem and the inversion formula, see \cite[Theorems~5.3 and~5.5]{LiebLoss2001}, the extended transform $\Ft$ has the inverse \eqref{eq:Ft-inverse} for every $G\in L^2(\Rb)$, and $\Ft^{-1}G$ is real-valued if and only if $G(-\xi)=\overline{G(\xi)}$ for almost every $\xi\in\Rb$. Finally, we let $\mu_\theta$ be the image of the finite measure $z^{1-\theta}\,\dd F(z)$ on $(0,\infty)$ under the map $z\mapsto-\log z$, whose Fourier transform is
\begin{equation}\label{eq:symbol}
	\wh{\mu_\theta}(\xi):=\int_\Rb\ee^{-\ii\xi v}\,\mu_\theta(\dd v)=\Eb\big[Z^{1-\theta+\ii\xi}\big],\qquad\xi\in\Rb.
\end{equation}
For measurable functions $g,h:(0,\infty)\to\Rb$, the substitutions $y=\ee^t$ and $s=-\log z$ in \eqref{eq:Kc} give $\ee^{\theta t}\,\Kc g(\ee^t)=\int_\Rb\tilde{g}(t-s)\,\mu_\theta(\dd s)=(\tilde{g}*\mu_\theta)(t)$. Thus,
\begin{equation}\label{eq:ConvEq-J}
	\Kc g=h\ \text{ a.e.}\quad\text{if and only if}\quad\tilde{g}*\mu_\theta=\tilde{h}\ \text{ a.e.}
\end{equation}
The proof has three parts, which rely on the auxiliary results of Appendix~\ref{app:Aux}.\vspace{1em}

\noindent\underline{\emph{Part 1}}: Let $J=J_1+J_2$ be a solution of \eqref{eq:J-IntEq} in $\Jc_\theta$, and let $m_J$ be the risk-aversion measure of $J$. We show that $J_1$ is given by \eqref{eq:J1} and that $\Kc J_2=I_2$ a.e. By Lemma~\ref{lem:KcL}, $\Kc J_2$ is finite a.e.\ and belongs to $\Lc_\theta$. Since $J_1\ge0$ and $\Kc J=I$, the function $\Kc J_1=I-\Kc J_2$ is finite a.e., so Lemma~\ref{lem:Mixture} yields $\Kc J_1\in\PM$ with risk-aversion measure $\Eb[Z^{1-1/\gam}]\,m_J(\dd\gam)$. Furthermore, $\Kc J_1-I_1=I_2-\Kc J_2$ a.e., in which the left side is the difference of two elements of $\PM$ and the right side belongs to $\Lc_\theta$. Thus, $\Kc J_1=\Kc J_1+0=I_1+(\Kc J_1-I_1)$ are two decompositions of $\Kc J_1$ in the sense of \eqref{eq:J-decomp}, and Lemma~\ref{lem:Decomp} yields $\Kc J_2=I_2$ a.e.\ and $\Eb[Z^{1-1/\gam}]\,m_J(\dd\gam)=m(\dd\gam)$. Since these measures are finite, $\Eb[Z^{1-1/\gam}]$ is finite and positive for $m_J$-almost every $\gam$, so $m_J(\dd\gam)=m(\dd\gam)/\Eb[Z^{1-1/\gam}]$, which is \eqref{eq:J1}.\vspace{1em}

\noindent\underline{\emph{Part 2 (uniqueness and necessity of the Picard condition)}}: By Part 1, every solution $J=J_1+J_2$ of \eqref{eq:J-IntEq} in $\Jc_\theta$ has the component $J_1$ in \eqref{eq:J1}, and, by \eqref{eq:ConvEq-J}, the tilted version $\Jt_2\in L^2(\Rb)$ of its other component solves the convolution equation $\Jt_2*\mu_\theta=\It_2$. By Lemma~\ref{lem:Picard}, this equation has at most one solution in $L^2(\Rb)$, so \eqref{eq:J-IntEq} has at most one solution in $\Jc_\theta$. By the same lemma, if a solution exists, then $\wh{\It_2}\big/\wh{\mu_\theta}\in L^2(\Rb)$, which is the Picard condition \eqref{eq:picard} by \eqref{eq:Fourier} and \eqref{eq:symbol}, and $\wh{\Jt_2}=\wh{\It_2}\big/\wh{\mu_\theta}$ a.e., which is the characterization \eqref{eq:J2} of $J_2$.\vspace{1em}

\noindent\underline{\emph{Part 3 (sufficiency of the Picard condition)}}: Suppose that \eqref{eq:picard} holds, and define $J_1$ by \eqref{eq:J1}. By Lemma~\ref{lem:Nonvanishing}, the function $\gam\mapsto1/\Eb[Z^{1-1/\gam}]$ is positive and bounded on $[\gam_0,\infty)$, so the risk-aversion measure $m(\dd\gam)\big/\Eb[Z^{1-1/\gam}]$ of $J_1$ is finite, nonnegative, and supported on $[\gam_0,\infty)$. Thus, $J_1\in\PM$, and $\Kc J_1=I_1$ by Lemma~\ref{lem:Mixture}. Next, by \eqref{eq:picard}, $\wh{\It_2}\big/\wh{\mu_\theta}\in L^2(\Rb)$, so Lemma~\ref{lem:Picard} provides a real-valued solution $\Jt_2\in L^2(\Rb)$ of $\Jt_2*\mu_\theta=\It_2$. The function $J_2(y):=y^{-\theta}\Jt_2(\log y)$ belongs to $\Lc_\theta$ by \eqref{eq:tilt}, and $\Kc J_2=I_2$ a.e.\ by \eqref{eq:ConvEq-J}. By linearity, $J:=J_1+J_2\in\Jc_\theta$ solves \eqref{eq:J-IntEq}.

\subsection{Auxiliary results for the proof of Theorem~\ref{thm:IntEq}}\label{app:Aux}
The following results use the notation of Appendix~\ref{app:IntEq}, and Assumption~\ref{asmp:IntEq} is in force throughout.

\begin{lemma}\label{lem:KcL}
Let $g\in\Lc_\theta$. Then, the integral in \eqref{eq:Kc} converges absolutely for almost every $y>0$, and $\Kc g\in\Lc_\theta$ with $\|\Kc g\|_{\Lc_\theta}\le\Eb[Z^{1-\theta}]\,\|g\|_{\Lc_\theta}$.
\end{lemma}
\begin{proof}
By the substitution $u=yz$, $\|g(\,\cdot\,z)\|_{\Lc_\theta}=z^{-\theta}\|g\|_{\Lc_\theta}$ for every $z>0$. Minkowski's integral inequality, thus, yields $\|\Kc|g|\|_{\Lc_\theta}\le\int_0^\infty z\,\|g(\,\cdot\,z)\|_{\Lc_\theta}\,\dd F(z)=\Eb[Z^{1-\theta}]\,\|g\|_{\Lc_\theta}<\infty$. In particular, $\Kc|g|(y)<\infty$ for almost every $y>0$, and the claim follows since $|\Kc g|\le\Kc|g|$.
\end{proof}

\begin{lemma}\label{lem:Mixture}
Let $g\in\PM$ with risk-aversion measure $m_g$. Then,
\begin{equation}\label{eq:Kc-PM}
	\Kc g(y)=\int_0^\infty y^{-1/\gam}\,\Eb\big[Z^{1-1/\gam}\big]\,m_g(\dd\gam)\in[0,\infty],\qquad y>0.
\end{equation}
Furthermore, $\Kc g(y)<\infty$ for some $y>0$ if and only if $\int_0^\infty\Eb[Z^{1-1/\gam}]\,m_g(\dd\gam)<\infty$, in which case $\Kc g\in\PM$ with risk-aversion measure $\Eb[Z^{1-1/\gam}]\,m_g(\dd\gam)$.
\end{lemma}
\begin{proof}
The identity \eqref{eq:Kc-PM} holds by Tonelli's theorem. Let $\gam_1>0$ be such that $\operatorname{supp}(m_g)\subseteq[\gam_1,\infty)$. Then, $\min\{1,y^{-1/\gam_1}\}\le y^{-1/\gam}\le\max\{1,y^{-1/\gam_1}\}$ for all $y>0$ and $\gam\ge\gam_1$, so the right side of \eqref{eq:Kc-PM} is finite for some $y>0$ if and only if $\Eb[Z^{1-1/\gam}]\,m_g(\dd\gam)$ is a finite measure. In this case, it is a nonnegative measure supported on $[\gam_1,\infty)$, and \eqref{eq:Kc-PM} identifies $\Kc g$ as the element of $\PM$ with this risk-aversion measure.
\end{proof}

\begin{lemma}\label{lem:SymbolNonzero}
The function $\wh{\mu_\theta}$ in \eqref{eq:symbol} is nonzero a.e. That is, $\Eb[Z^{1-\theta+\ii\xi}]\ne0$ for almost every $\xi\in\Rb$.
\end{lemma}
\begin{proof}
Let $\theta_*:=1$ if $\theta\le0$ and $\theta_*:=0$ if $\theta>0$, so that $\theta_*\ne\theta$ and $\Eb[Z^{1-\theta_*}]=1$. Let $S$ be the open strip of all $\sigma\in\mathds{C}$ with $\operatorname{Re}\sigma$ strictly between $\theta$ and $\theta_*$, and set $\Phi(\sigma):=\Eb[Z^{1-\sigma}]$ for $\sigma$ in its closure $\bar{S}$, so that $\Phi(\theta-\ii\xi)=\wh{\mu_\theta}(\xi)$ for all $\xi\in\Rb$. Since $|z^{1-\sigma}|\le z^{1-\theta}+z^{1-\theta_*}$ for all $z>0$ and $\sigma\in\bar{S}$, and since $\Eb[Z^{1-\theta}]<\infty$ by Assumption~\ref{asmp:IntEq}, dominated convergence yields that $\Phi$ is bounded and continuous on $\bar{S}$ and analytic in $S$. Furthermore, $\Phi(\sigma)>0$ for every real $\sigma\in S$, so $\Phi$ is not identically zero. Let $\mathds{D}$ be the open unit disc, and let $\zeta(z):=\theta+\frac{\theta_*-\theta}{\ii\pi}\log\big(\ii\,\frac{1+z}{1-z}\big)$ for $z\in\mathds{D}$, in which $\log$ is the principal branch of the logarithm. Then, $\zeta$ maps $\mathds{D}$ conformally onto $S$, as the composition of a conformal map of $\mathds{D}$ onto the upper half-plane and a conformal map of the upper half-plane onto $S$. It extends continuously to the arc $\{\ee^{\ii t}:\pi<t<2\pi\}$ with $\zeta(\ee^{\ii t})=\theta-\ii\,\xi(t)$, in which $\xi(t):=\frac{\theta_*-\theta}{\pi}\log\big(-\cot(t/2)\big)$ is a continuously differentiable and strictly monotone map of $(\pi,2\pi)$ onto $\Rb$. The function $\Phi\circ\zeta$ is bounded and analytic in $\mathds{D}$ and not identically zero. By \cite[Theorem~17.18]{Rudin1987}, its radial limit $\lim_{r\uparrow1}\Phi\big(\zeta(r\ee^{\ii t})\big)$ is, therefore, nonzero for almost every $t\in(0,2\pi)$. For $\pi<t<2\pi$, this limit equals $\wh{\mu_\theta}\big(\xi(t)\big)$ by the continuity of $\zeta$ and $\Phi$. Hence, the set of all $t\in(\pi,2\pi)$ with $\wh{\mu_\theta}(\xi(t))=0$ is a null set, and so is its image under $\xi$, which is the zero set of $\wh{\mu_\theta}$.
\end{proof}

\begin{lemma}\label{lem:Picard}
Let $\psi\in L^2(\Rb)$ be real-valued. Then, the equation $\phi*\mu_\theta=\psi$ has at most one solution $\phi\in L^2(\Rb)$. Furthermore, a solution exists if and only if $\wh{\psi}\big/\wh{\mu_\theta}\in L^2(\Rb)$, in which case it is real-valued and characterized by $\wh{\phi}=\wh{\psi}\big/\wh{\mu_\theta}$ a.e.
\end{lemma}
\begin{proof}
Since $\mu_\theta$ is a finite measure with total mass $\Eb[Z^{1-\theta}]$, its Fourier transform $\wh{\mu_\theta}$ is bounded and continuous. For $\phi\in L^1(\Rb)\cap L^2(\Rb)$, Fubini's theorem yields $\wh{\phi*\mu_\theta}=\wh{\mu_\theta}\,\wh{\phi}$. Both sides of this identity are bounded linear operators of $\phi$ on $L^2(\Rb)$, by Minkowski's inequality, which yields $\|\phi*\mu_\theta\|_{L^2}\le\mu_\theta(\Rb)\,\|\phi\|_{L^2}$, and by Plancherel's theorem. Since $L^1(\Rb)\cap L^2(\Rb)$ is dense in $L^2(\Rb)$, the identity extends to every $\phi\in L^2(\Rb)$. By the injectivity of the Fourier transform on $L^2(\Rb)$, a function $\phi\in L^2(\Rb)$, thus, solves $\phi*\mu_\theta=\psi$ if and only if $\wh{\mu_\theta}\,\wh{\phi}=\wh{\psi}$ a.e. Since $\wh{\mu_\theta}\ne0$ a.e.\ by Lemma~\ref{lem:SymbolNonzero}, this identity determines $\wh{\phi}$ and, thus, $\phi$, and it has a solution in $L^2(\Rb)$ if and only if $\wh{\psi}\big/\wh{\mu_\theta}\in L^2(\Rb)$, by Plancherel's theorem. Finally, $\wh{\mu_\theta}(-\xi)=\overline{\wh{\mu_\theta}(\xi)}$ and $\wh{\psi}(-\xi)=\overline{\wh{\psi}(\xi)}$, since $\mu_\theta$ and $\psi$ are real, so $\wh{\phi}$ has the same symmetry, and $\phi$ is real-valued.
\end{proof}

\begin{lemma}\label{lem:Nonvanishing}
For $\gam\ge\gam_0$, $\Eb[Z^{1-1/\gam}]$ is finite and bounded away from zero.
\end{lemma}
\begin{proof}
Note that $z^s\le z^{s_1}+z^{s_2}$ for $z>0$ and $s_1\le s\le s_2$. Furthermore, $\Eb[Z]=1$, and $\Eb[Z^{1-1/\gam_0}]<\infty$ by Assumption~\ref{asmp:IntEq}. Thus, the function $s\mapsto\Eb[Z^s]$ is finite on the compact interval $[1-1/\gam_0,1]$, and it is continuous there by dominated convergence. Being also positive, it is bounded away from zero on this interval. Then, the claim follows, since $1-1/\gam\in[1-1/\gam_0,1)$ for every $\gam\ge\gam_0$.
\end{proof}

\section{Proofs in Section~\ref{sec:InverseMarginalSol}}\label{app:proofs-regular}

\subsection{Proof of Theorem~\ref{thm:InvMarg}}\label{app:InvMarg}

Throughout the proof, we use the notation of Appendix~\ref{app:IntEq}. Let $G(\xi):=\Ft I_2(\xi)/\Eb[Z^{1-\theta+\ii\xi}]$ for $\xi\in\Rb$, so that \eqref{eq:InvMargCond} reads $\tau_2=\frac{1}{2\pi}\int_{\Rb}\sqrt{\theta^2+\xi^2}\,|G(\xi)|\,\dd\xi<\tau_1$. In particular, $\tau_1>0$ and $\tau_2<\infty$. By \eqref{eq:picard} and \eqref{eq:J2}, $G=\wh{\Jt_2}\in L^2(\Rb)$. $G$ is also integrable, since $\int_{|\xi|>1}|G(\xi)|\,\dd\xi\le\int_{\Rb}|\xi G(\xi)|\,\dd\xi<\infty$ and $\int_{|\xi|\le1}|G(\xi)|\,\dd\xi\le\sqrt2\,\|G\|_{L^2}$. Thus, by dominated convergence, the function $g(t):=\frac{1}{2\pi}\int_{\Rb}\ee^{\ii\xi t}G(\xi)\,\dd\xi$, $t\in\Rb$, is continuously differentiable with $g'(t)=\frac{1}{2\pi}\int_{\Rb}\ii\xi\,\ee^{\ii\xi t}G(\xi)\,\dd\xi$. Since $G\in L^1(\Rb)\cap L^2(\Rb)$, we have $g\in L^2(\Rb)$ with $\wh{g}=G=\wh{\Jt_2}$ by Plancherel's theorem, so $g=\Jt_2$ a.e.\ by the injectivity of the Fourier transform on $L^2(\Rb)$ and we may take $\Jt_2=g$. Then, $J_2(y)=y^{-\theta}\Jt_2(\log y)$ is continuously differentiable on $(0,\infty)$ with $\Tc J_2(y)=y^{-\theta}\big(\theta\,\Jt_2(\log y)-\Jt_2'(\log y)\big)$, so that
\begin{equation}\label{eq:TcJ2-bound}
	\big|\Tc J_2(y)\big|=\frac{y^{-\theta}}{2\pi}\,\Big|\int_{\Rb}\ee^{\ii\xi\log y}\,(\theta-\ii\xi)\,G(\xi)\,\dd\xi\Big|\le\tau_2\,y^{-\theta},\qquad y>0,
\end{equation}
since $|\theta-\ii\xi|=\sqrt{\theta^2+\xi^2}$. Next, differentiating \eqref{eq:J1} under the integral sign, which is permitted since $1/\gam\le1/\gam_0$ on the support of $m$, yields
\begin{equation}\label{eq:TcJ1}
	\Tc J_1(y)=\int_0^\infty\frac{y^{-1/\gam}}{\gam\,\Eb[Z^{1-1/\gam}]}\,m(\dd\gam),\qquad y>0.
\end{equation}
Thus, the integral on the right side of \eqref{eq:InvMargCond} is $y^\theta\,\Tc J_1(y)$, so that $\tau_1$ is the infimum of $\Tc J_1(y)/y^{-\theta}$ over $y>0$, and $y^{-\theta}\le\Tc J_1(y)/\tau_1$ for all $y>0$. Since $\Tc J-\Tc J_1=\Tc J_2$, \eqref{eq:TcJ2-bound} yields \eqref{eq:J-slope}. In particular, $\Tc J(y)\ge(1-\tau_2/\tau_1)\,\Tc J_1(y)>0$, that is, $J'(y)<0$ for all $y>0$. By Lemma~\ref{lem:Pointwise} below, $J$ has the limits \eqref{eq:J-Inada}. It is, therefore, a bijection of $(0,\infty)$ onto itself, and $U_\circ(x):=\int_1^xJ^{-1}(s)\,\dd s$, $x>0$, belongs to $\Uc$, with $U_\circ'=J^{-1}$ and $U_\circ''=1/(J'\circ J^{-1})<0$. That is, $J$ is the inverse marginal of $U_\circ$.

\begin{lemma}\label{lem:Pointwise}
Let $J\in\Jc_\theta$ satisfy \eqref{eq:J-IntEq} for almost every $y>0$ with $I$ and $Z$ satisfying Assumption~\ref{asmp:IntEq}. Assume further that $I$ is the inverse marginal of a function in $\Uc$ and that $J$ is decreasing on $(0,\infty)$. Then, $J$ satisfies \eqref{eq:J-IntEq} for every $y>0$. Furthermore,
\begin{equation}\label{eq:J-Inada}
	\lim_{y\downarrow 0} J(y)=\infty\qquad\text{and}\qquad \lim_{y\uparrow\infty} J(y)=0.
\end{equation}
\end{lemma}
\begin{proof}
Let $\Kc J(y):=\Eb[ZJ(yZ)]$ denote the left side of \eqref{eq:J-IntEq}, and let $N$ be a Lebesgue null set outside of which \eqref{eq:J-IntEq} holds and $\Eb[Z|J(yZ)|]<\infty$. Such a set exists, since, in the decomposition \eqref{eq:J-decomp} of $J$, we have $J_1\ge0$ and, by Lemma~\ref{lem:KcL}, $\Eb[Z|J_2(yZ)|]<\infty$ for almost every $y>0$. For $y_1<y<y_2$ with $y_1,y_2\notin N$, the monotonicity of $J$ gives $\Eb[Z|J(yZ)|]\le\Eb[Z|J(y_1Z)|]+\Eb[Z|J(y_2Z)|]<\infty$. Since $N$ is a null set, every $y>0$ lies in such an interval, so $\Kc J$ is finite on $(0,\infty)$, and it is decreasing since $J$ is decreasing and $Z>0$. For any $y>0$, choose $y_k'\uparrow y$ and $y_k''\downarrow y$ outside $N$. Then, $I(y_k'')=\Kc J(y_k'')\le\Kc J(y)\le\Kc J(y_k')=I(y_k')$, and letting $k\uparrow\infty$ yields $\Kc J(y)=I(y)$ by the continuity of $I$. Thus, \eqref{eq:J-IntEq} holds for every $y>0$.

Next, we show \eqref{eq:J-Inada}. Since $J$ is decreasing, the limits $M:=J(0^+)\in(-\infty,\infty]$ and $L:=J(\infty)\in[-\infty,\infty)$ exist. For $y\ge1$, the random variable $J(Z)-J(yZ)$ is nonnegative, and it increases to $J(Z)-L$ as $y\uparrow\infty$. By the monotone convergence theorem and $\Eb[Z]=1$, we have $\Eb[Z(J(Z)-J(yZ))]\to\Eb[Z(J(Z)-L)]$, that is, $I(1)-I(y)\to I(1)-L$, with the convention that the right side is $\infty$ if $L=-\infty$. Since $I(\infty)=0$, we obtain $L=0$. Similarly, for $y\le1$, the nonnegative random variable $J(yZ)-J(Z)$ increases to $M-J(Z)$ as $y\downarrow0$, so $I(y)-I(1)\to M-I(1)$, and $I(0^+)=\infty$ yields $M=\infty$.
\end{proof}

\subsection{Proof of Theorem~\ref{thm:InvProblem}}\label{app:InvProblem}
The proof relies on the following result, which  
follows directly from \cite[Theorem~2.0]{KramkovSchachermayer1999}, and we omit the details.
In its statement, $U(0):=\lim_{x\downarrow0}U(x)$ and $\Eb[U(X)]:=-\infty$ whenever $\Eb[U(X)^-]=\infty$.
\begin{lemma}\label{lem:Euler}
Let $V,U\in\Uc$, and let $I:=(V')^{-1}$ and $J:=(U')^{-1}$ be their inverse marginals. Then, \eqref{eq:InvProblem} holds if and only if the following two conditions hold.

\noindent $(i)$ The inverse marginal $J$ satisfies the integral equation \eqref{eq:IntegralEq}.

\noindent $(ii)$ There exists $x_0>0$ such that
\begin{equation}\label{eq:Level}
	V(x_0)=\Eb\Big[U\Big(J\big(V'(x_0)Z\big)\Big)\Big].
\end{equation}

\noindent Furthermore, under $(i)$ and $(ii)$, $X^*:=J\big(V'(x)Z\big)$ is the unique optimal terminal wealth in \eqref{eq:InvProblem} for each initial wealth $x>0$, and
\begin{equation}\label{eq:Euler-optimal}
	V(x) = \Eb\left[U\Big(J\big(V'(x)Z\big)\Big)\right],\qquad x>0.
\end{equation}
\end{lemma}

In the proof of the theorem, let $U_\circ(x):=\int_1^xJ^{-1}(s)\,\dd s$, $x>0$. As shown in the proof of Theorem~\ref{thm:InvMarg}, $U_\circ\in\Uc$ and $J$ is its inverse marginal, so a function in $\Uc$ has inverse marginal $J$ if and only if it equals $U_\circ+c$ for a constant $c\in\Rb$.

\noindent\underline{\emph{Part 1 (finiteness of the expected utility)}}: We show that, for every $y>0$, the random variable $U_\circ\big(J(yZ)\big)$ is integrable if and only if \eqref{eq:FiniteUtilityCond} holds. Since $U_\circ'(J(y))=y$, we have $\frac{\dd}{\dd y}U_\circ(J(y))=y\,J'(y)=-\Tc J(y)$, and \eqref{eq:J-slope} yields $\big(1-\frac{\tau_2}{\tau_1}\big)\Tc J_1\le\Tc J\le\big(1+\frac{\tau_2}{\tau_1}\big)\Tc J_1$. Thus, for all $y,z>0$, the difference $\big|U_\circ\big(J(yz)\big)-U_\circ\big(J(y)\big)\big|$ lies between $\big(1-\frac{\tau_2}{\tau_1}\big)$ and $\big(1+\frac{\tau_2}{\tau_1}\big)$ times $\big|\int_y^{yz}\Tc J_1(t)\,\dd t\big|$. By \eqref{eq:TcJ1} and Tonelli's theorem,
\[
	\int_y^{yz}\Tc J_1(t)\,\dd t=\int_0^\infty\frac{y^{1-1/\gam}}{\Eb[Z^{1-1/\gam}]}\;\frac{z^{1-1/\gam}-1}{\gam-1}\,m(\dd\gam),
\]
in which the fraction $(z^{1-1/\gam}-1)/(\gam-1)$ is understood as $\log z$ at $\gam=1$. This fraction equals $\gam^{-1}\int_1^zt^{-1/\gam}\,\dd t$ and, thus, has the sign of $z-1$ for every $\gam>0$. Setting $z=Z$, taking expectations, and applying Tonelli's theorem once more, we obtain that $U_\circ\big(J(yZ)\big)$ is integrable if and only if $\int_0^\infty\frac{y^{1-1/\gam}}{\Eb[Z^{1-1/\gam}]}\,\frac{\Eb|Z^{1-1/\gam}-1|}{|\gam-1|}\,m(\dd\gam)<\infty$. On $[\gam_0,\infty)$, the first factor of the integrand is bounded from above and from below by positive constants, by Lemma~\ref{lem:Nonvanishing} and since $\Eb[Z^{1-1/\gam}]\le\Eb[Z^{1-1/\gam_0}]+1$. The last condition is, therefore, equivalent to \eqref{eq:FiniteUtilityCond}.

\noindent\underline{\emph{Part 2 (sufficiency)}}: Suppose that \eqref{eq:FiniteUtilityCond} holds. By Part 1 with $y=V'(1)$, the random variable $U_\circ\big(J(V'(1)Z)\big)$ is integrable. The function $U$ in \eqref{eq:InvProblemSol} is, thus, well defined, and $U=U_\circ+c$ with $c:=V(1)-\Eb\big[U_\circ\big(J(V'(1)Z)\big)\big]$. In particular, $U\in\Uc$, its inverse marginal is $J$, and $\Eb\big[U\big(J(V'(1)Z)\big)\big]=V(1)$, which is condition $(ii)$ of Lemma~\ref{lem:Euler} with $x_0=1$. Furthermore, by Lemma~\ref{lem:Pointwise}, $J$ satisfies \eqref{eq:J-IntEq} for every $y>0$, which is condition $(i)$ of Lemma~\ref{lem:Euler}. The lemma then yields that $U$ satisfies \eqref{eq:InvProblem}, that is, $U$ is a solution of problem \eqref{eq:InvProblem}, and that $X^*=J\big(V'(x)Z\big)$ is the unique optimal terminal wealth in \eqref{eq:InvProblem} for each initial wealth $x>0$.

\noindent\underline{\emph{Part 3 (uniqueness and necessity)}}: Consider an arbitrary solution of problem \eqref{eq:InvProblem} whose inverse marginal belongs to $\Jc_\theta$. By Lemma~\ref{lem:Euler}, its inverse marginal satisfies \eqref{eq:J-IntEq} and, thus, coincides with $J$ by Theorem~\ref{thm:IntEq} and the continuity of the two functions. The solution, therefore, equals $U_\circ+c$ for a constant $c\in\Rb$. By condition $(ii)$ of Lemma~\ref{lem:Euler}, the random variable $U_\circ\big(J(V'(x_0)Z)\big)$ is integrable for some $x_0>0$, and Part 1 yields \eqref{eq:FiniteUtilityCond}. Thus, if \eqref{eq:FiniteUtilityCond} fails, then no such solution exists. Furthermore, \eqref{eq:Euler-optimal} at $x=1$ gives $c=V(1)-\Eb\big[U_\circ\big(J(V'(1)Z)\big)\big]$, that is, the solution is the function $U$ in \eqref{eq:InvProblemSol}.

\section{Proofs in Section~\ref{sec:Regular}}\label{app:proofs-Regular}
\subsection{Proof of Proposition~\ref{prop:WellPosed}}\label{app:WellPosed}
Using the notation of Appendix~\ref{app:IntEq}, we have
\begin{equation}\label{eq:Lc-Plancherel}
	\|g\|_{\Lc_\theta}^2=\frac{1}{2\pi}\int_{-\infty}^\infty|\Ft g(\xi)|^2\,\dd\xi,\qquad g\in\Lc_\theta,
\end{equation}
by \eqref{eq:tilt}, \eqref{eq:Fourier}, and Plancherel's theorem. Recall also that $\varphi_\theta=\wh{\mu_\theta}$ by \eqref{eq:symbol} and that, for $h\in\Lc_\theta$, the solution $J_2^h$ of \eqref{eq:J2} with $I_2+h$ in place of $I_2$ exists if and only if $\Ft(I_2+h)/\varphi_\theta\in L^2(\Rb)$, by Lemma~\ref{lem:Picard}, in which case $\Ft J_2^h=\Ft(I_2+h)/\varphi_\theta$ a.e.\vspace{1em}

\noindent\underline{\emph{Part 1 (the condition implies stability)}}: Suppose that $c:=\inf_{\xi\in\Rb}|\varphi_\theta(\xi)|>0$, and let $h\in\Lc_\theta$. Since $\Ft(I_2+h)\in L^2(\Rb)$ and $|\varphi_\theta|\ge c$, the solution $J_2^h$ exists. Since $\Ft(J_2^h-J_2)=\Ft h/\varphi_\theta$ a.e., \eqref{eq:Lc-Plancherel} yields $\|J_2^h-J_2\|_{\Lc_\theta}^2=\frac{1}{2\pi}\int_{-\infty}^\infty|\Ft h(\xi)|^2/|\varphi_\theta(\xi)|^2\,\dd\xi\le\|h\|_{\Lc_\theta}^2/c^2$, which is \eqref{eq:Lipschitz}. In particular, both requirements of Definition~\ref{def:stable} hold, with any $r>0$.\vspace{1em}

\noindent\underline{\emph{Part 2 (stability implies the condition)}}: Suppose that $\inf_{\xi\in\Rb}|\varphi_\theta(\xi)|=0$. For $k\ge1$, let $A_k:=\{\xi\in\Rb:2^{-k-1}\le|\varphi_\theta(\xi)|<2^{-k}\}$, which is symmetric around the origin since $\varphi_\theta(-\xi)=\overline{\varphi_\theta(\xi)}$. For every $K\ge1$, the set $\{\xi\in\Rb:|\varphi_\theta(\xi)|<2^{-K}\}$ is open, by the continuity of $\varphi_\theta$, and nonempty, whereas the zero set of $\varphi_\theta$ is a null set by Lemma~\ref{lem:SymbolNonzero}. Hence, $A_k$ has positive Lebesgue measure for infinitely many values of $k$. For each such $k$, we choose a bounded symmetric set $E_k\subseteq A_k$ with positive Lebesgue measure $|E_k|$, and we define $G:=\sum_k\big(2^k|E_k|\big)^{-1/2}\,\Ib_{E_k}$, in which the sum runs over these values of $k$. Then, $G$ is real-valued and even with $\int_{\Rb}G(\xi)^2\,\dd\xi=\sum_k2^{-k}<\infty$ and, thus, there exists $h\in\Lc_\theta$ with $\Ft h=G$, as noted in Appendix~\ref{app:IntEq}. On the other hand, $|\varphi_\theta|<2^{-k}$ on $E_k$, so that $\int_{-\infty}^\infty|\Ft h(\xi)|^2/|\varphi_\theta(\xi)|^2\,\dd\xi\ge\sum_k4^k\big(2^k|E_k|\big)^{-1}|E_k|=\infty$. Since $\Ft I_2/\varphi_\theta\in L^2(\Rb)$ by the Picard condition for $I_2$, the quotient $\Ft(I_2+\eps h)/\varphi_\theta$ does not belong to $L^2(\Rb)$ for any $\eps\ne0$. That is, $I_2+\eps h$ violates the Picard condition for every $\eps\ne0$, while $\|\eps h\|_{\Lc_\theta}\to0$ as $\eps\to0$. Thus, the first requirement of Definition~\ref{def:stable} fails for every $r>0$, and $J_2$ is not stable.

\subsection{Proof of Proposition~\ref{prop:Tikhonov}}\label{app:RegLemma}
To ease the notation, we write $w(\xi):=1+\theta^2+\xi^2$, $\Lambda:=\Ft(I_2+h)$, and $\rho_\al:=\overline{\varphi_\theta}/(|\varphi_\theta|^2+\al w)$, so that the integrand in \eqref{eq:J2-reg} is $y^{-\theta+\ii\xi}\rho_\al(\xi)\Lambda(\xi)$, and $\Lambda\in L^2(\Rb)$ by \eqref{eq:Lc-Plancherel}. Since $|\varphi_\theta|^2+\al w\ge2|\varphi_\theta|\sqrt{\al w}$ and $|\varphi_\theta|\le\Eb[Z^{1-\theta}]$, we have
\begin{equation}\label{eq:rho-bound1}
	\sqrt{w(\xi)}\,|\rho_\al(\xi)|\le\min\Big\{\frac{1}{2\sqrt{\al}},\,\frac{\Eb[Z^{1-\theta}]}{\al\sqrt{w(\xi)}}\Big\},\qquad\xi\in\Rb.
\end{equation}
Since $\int_\Rb w(\xi)^{-1}\,\dd\xi<\infty$, the function $\Lambda/\sqrt{w}$ is integrable by the Cauchy--Schwarz inequality. Hence, by \eqref{eq:rho-bound1}, the functions $G:=\rho_\al \Lambda$ and $\sqrt{w}\,G$ are integrable, and $\int_\Rb w\,|G|^2\,\dd\xi\le\|\Lambda\|_{L^2}^2/(4\al)$. We prove $(ii)$ first, since $(i)$ relies on it.

$(ii)$ The integral in \eqref{eq:J2-reg} converges absolutely, since $G$ is integrable and $|y^{-\theta+\ii\xi}|=y^{-\theta}$. Let $\Jt(t):=\frac{1}{2\pi}\int_\Rb\ee^{\ii\xi t}G(\xi)\,\dd\xi$ for $t\in\Rb$, so that $\Jt$ is the tilted version \eqref{eq:tilt} of $J_2^{(\al,h)}$. Since $I_2+h$ and $\mu_\theta$ are real, we have $\overline{\Lambda(\xi)}=\Lambda(-\xi)$ and $\overline{\rho_\al(\xi)}=\rho_\al(-\xi)$, so $\overline{G(\xi)}=G(-\xi)$, and $\Jt$ is real-valued. As $G\in L^1(\Rb)\cap L^2(\Rb)$, the function $\Jt$ belongs to $L^2(\Rb)$ with $\wh{\Jt}=G$ by Plancherel's theorem. That is, $J_2^{(\al,h)}\in\Lc_\theta$ with
\begin{equation}\label{eq:Reg-transform}
	\Ft J_2^{(\al,h)}(\xi)=\rho_\al(\xi)\Lambda(\xi),\qquad\text{for almost every }\xi\in\Rb.
\end{equation}
The function $\Jt$ is continuously differentiable with $\Jt'(t)=\frac{1}{2\pi}\int_\Rb\ii\xi\,\ee^{\ii\xi t}G(\xi)\,\dd\xi$, since $\xi G(\xi)$ is integrable. Thus, $J_2^{(\al,h)}$ is continuously differentiable on $(0,\infty)$, and, by \eqref{eq:Tc}, the tilted version of $\Tc J_2^{(\al,h)}$ is $\theta\Jt-\Jt'$, which equals $\frac{1}{2\pi}\int_\Rb\ee^{\ii\xi t}(\theta-\ii\xi)G(\xi)\,\dd\xi$. Since $|\theta-\ii\xi|\le\sqrt{w(\xi)}$, the function $(\theta-\ii\xi)G(\xi)$ is integrable and square integrable, and it has the same conjugation symmetry as $G$. By the same argument, $\Tc J_2^{(\al,h)}$ belongs to $\Lc_\theta$ with $\Ft\big(\Tc J_2^{(\al,h)}\big)(\xi)=(\theta-\ii\xi)G(\xi)$.

$(i)$ Let $g\in\Lc_\theta$ be locally absolutely continuous with $\Tc g\in\Lc_\theta$. By \eqref{eq:tilt} and \eqref{eq:Tc}, its tilted version $\tilde g$ is locally absolutely continuous with $\tilde g'=\theta\tilde g-\widetilde{\Tc g}\in L^2(\Rb)$, so $\wh{\tilde g'}(\xi)=\ii\xi\,\wh{\tilde g}(\xi)$ for almost every $\xi\in\Rb$ by \cite[Theorem~7.9]{LiebLoss2001}, and $\Ft(\Tc g)=(\theta-\ii\xi)\Ft g$. Furthermore, $\Kc g(y)=\Eb[Zg(yZ)]$ belongs to $\Lc_\theta$ by Lemma~\ref{lem:KcL}, its tilted version is $\tilde g*\mu_\theta$ by \eqref{eq:ConvEq-J}, and $\Ft(\Kc g)=\varphi_\theta\,\Ft g$ by the proof of Lemma~\ref{lem:Picard}. By \eqref{eq:Lc-Plancherel}, the functional in \eqref{eq:Tikhonov} is, thus, equal to $\frac{1}{2\pi}\int_\Rb\big(|\varphi_\theta\,\Ft g-\Lambda|^2+\al\,w\,|\Ft g|^2\big)\,\dd\xi$. For fixed $\xi$ and $u\in\mathds{C}$, completing the square gives $|\varphi_\theta u-\Lambda|^2+\al w|u|^2=(|\varphi_\theta|^2+\al w)\,|u-\rho_\al \Lambda|^2+\al w|\Lambda|^2/(|\varphi_\theta|^2+\al w)$. Thus, the integrand has the unique minimizer $u=\rho_\al(\xi)\Lambda(\xi)$. By $(ii)$ and \eqref{eq:Reg-transform}, $J_2^{(\al,h)}$ belongs to the class of $(i)$, and its transform attains this minimum at almost every $\xi$. Hence, $J_2^{(\al,h)}$ minimizes \eqref{eq:Tikhonov}, and any other minimizer $g$ in the class satisfies $\Ft g=\Ft J_2^{(\al,h)}$ a.e., so $g=J_2^{(\al,h)}$ by the injectivity of the Fourier transform on $L^2(\Rb)$ and the continuity of both functions.

$(iii)$ Let $h'\in\Lc_\theta$. By \eqref{eq:Reg-transform} and the linearity of $\Ft$, we have $\Ft\big(J_2^{(\al,h)}-J_2^{(\al,h')}\big)=\rho_\al\,\Ft(h-h')$ and $\Ft\big(\Tc J_2^{(\al,h)}-\Tc J_2^{(\al,h')}\big)(\xi)=(\theta-\ii\xi)\rho_\al(\xi)\,\Ft(h-h')(\xi)$. By \eqref{eq:Lc-Plancherel}, the left side of \eqref{eq:Reg-Lipschitz} equals $\frac{1}{2\pi}\int_\Rb w\,|\rho_\al|^2\,|\Ft(h-h')|^2\,\dd\xi$, which is at most $\|h-h'\|_{\Lc_\theta}^2/(4\al)$ by \eqref{eq:rho-bound1}.

$(iv)$ By \eqref{eq:Reg-transform} with $h=0$ and by \eqref{eq:J2}, $\Ft J_2^{(\al,0)}-\Ft J_2=(\rho_\al\varphi_\theta-1)\Ft J_2$ a.e. Since $\rho_\al\varphi_\theta-1=-\al w/(|\varphi_\theta|^2+\al w)$, \eqref{eq:Lc-Plancherel} gives
\begin{equation}\label{eq:Reg-bias}
	\big\|J_2^{(\al,0)}-J_2\big\|_{\Lc_\theta}^2=\frac{1}{2\pi}\int_{-\infty}^\infty\bigg(\frac{\al\,w(\xi)}{|\varphi_\theta(\xi)|^2+\al\,w(\xi)}\bigg)^2\,|\Ft J_2(\xi)|^2\,\dd\xi.
\end{equation}
For each $\xi$, the factor $\al w(\xi)/\big(|\varphi_\theta(\xi)|^2+\al w(\xi)\big)$ takes values in $(0,1]$ and is nondecreasing in $\al$, which gives the monotonicity of \eqref{eq:Reg-bias} in $\al$. As $\al\downarrow0$, the factor tends to zero a.e., since $\varphi_\theta\ne0$ a.e.\ by Lemma~\ref{lem:SymbolNonzero}. Since the integrand in \eqref{eq:Reg-bias} is dominated by $|\Ft J_2|^2$, which is integrable, dominated convergence yields that the right side of \eqref{eq:Reg-bias} tends to zero. Inequality \eqref{eq:Reg-error} follows from the triangle inequality $\|J_2^{(\al,h)}-J_2\|_{\Lc_\theta}\le\|J_2^{(\al,h)}-J_2^{(\al,0)}\|_{\Lc_\theta}+\|J_2^{(\al,0)}-J_2\|_{\Lc_\theta}$ combined with \eqref{eq:Reg-Lipschitz} for $h'=0$.

\subsection{Proof of Corollary~\ref{cor:SourceCondition}}\label{app:SourceCond}
Let $w$ be as in Appendix~\ref{app:RegLemma}. By \eqref{eq:J2}, $\Ft J_2=\Ft I_2/\varphi_\theta$ a.e., and $|\varphi_\theta|^2+\al w\ge2|\varphi_\theta|\sqrt{\al w}$. Hence, the integrand in \eqref{eq:Reg-bias} is at most $\frac{\al}{4}\,w(\xi)\,|\Ft I_2(\xi)|^2/|\varphi_\theta(\xi)|^4$, and integrating gives $\|J_2^{(\al,0)}-J_2\|_{\Lc_\theta}\le\frac{\sqrt{\al}}{2}\,S$ for all $\al>0$. For $\al=\al_0$, this bound and the second term on the right side of \eqref{eq:Reg-error} are both equal to $\frac{1}{2}\sqrt{S\,\|h\|_{\Lc_\theta}}$, and \eqref{eq:Reg-error} gives the claim.

\section{Proofs in Section~\ref{sec:Tilt}}\label{app:proofs-Tilt}
\subsection{Proof of Proposition~\ref{prop:TiltIndep}}\label{app:TiltIndep}
We start by showing that $I$ has the same decomposition \eqref{eq:I0-decomp} at every $\theta\in[\theta',\theta'']$, that is, $I_2\in\Lc_\theta$. By Assumption~\ref{asmp:IntEq} for the two tilting parameters, $I_2\in\Lc_{\theta'}\cap\Lc_{\theta''}$. Since $y^{2\theta-1}\le y^{2\theta'-1}+y^{2\theta''-1}$ for $y>0$ and $\theta\in[\theta',\theta'']$, \eqref{eq:Lc} yields $I_2\in\Lc_\theta$ for every such $\theta$, with
\begin{equation}\label{eq:tilt-interp}
	\|I_2\|_{\Lc_\theta}^2\le\|I_2\|_{\Lc_{\theta'}}^2+\|I_2\|_{\Lc_{\theta''}}^2=:M_0^2.
\end{equation}
Next, we show that the conditions of Theorem~\ref{thm:IntEq} hold at every $\theta\in[\theta',\theta'']$. Assumption~\ref{asmp:IntEq} holds at $\theta$ with the measure $m$, since $I_2\in\Lc_\theta$, as shown above, and $\Eb[Z^{1-\theta}]<\infty$ by the inequality $z^{1-\theta}\le z^{1-\theta'}+z^{1-\theta''}$, $z>0$. Let
\begin{equation}\label{eq:H-def}
	H(\theta-\ii\xi):=\frac{\mathcal{F}_\theta I_2(\xi)}{\Eb[Z^{1-\theta+\ii\xi}]},\qquad\xi\in\Rb,\quad\theta\in[\theta',\theta''],
\end{equation}
in which the denominator does not vanish by \eqref{eq:SymbolBound}. The Picard condition \eqref{eq:picard} at $\theta$ states that $H(\theta-\ii\cdot)$ is square integrable. It holds at $\theta'$ and $\theta''$ by assumption. Let $M^2:=\int_\Rb|H(\theta'-\ii\xi)|^2\,\dd\xi+\int_\Rb|H(\theta''-\ii\xi)|^2\,\dd\xi<\infty$. By Lemma~\ref{lem:TiltBound} below, the Picard condition holds at every $\theta\in(\theta',\theta'')$ as well. Thus, by Theorem~\ref{thm:IntEq}, \eqref{eq:J-IntEq} has a unique solution $J^\theta=J_1+J_2^\theta$ in $\Jc_\theta$ for every $\theta\in[\theta',\theta'']$, in which $J_1$ is given by \eqref{eq:J1} and, thus, does not depend on $\theta$, and $J_2^\theta\in\Lc_\theta$ satisfies $\mathcal{F}_\theta J_2^\theta=H(\theta-\ii\cdot)$ a.e.

We now show that $J^\theta$ is the same function for every $\theta\in[\theta',\theta'']$. Let $u$ be the function in Lemma~\ref{lem:Strip} below. For $\theta\in(\theta',\theta'')$, $\mathcal{F}_\theta J_2^\theta=H(\theta-\ii\cdot)$ is the Fourier transform of $\ee^{\theta t}u$ and, by \eqref{eq:Fourier}, of $\ee^{\theta t}J_2^\theta(\ee^t)$, so $J_2^\theta(\ee^t)=u(t)$ for almost every $t\in\Rb$. Thus, $J^\theta=J_1+J_2$ a.e.\ for every $\theta\in(\theta',\theta'')$, in which $J_2(y):=u(\log y)$ for $y>0$. By \eqref{eq:Lc-Plancherel} and Lemma~\ref{lem:TiltBound}, $2\pi\|J_2\|_{\Lc_\theta}^2\le M^2$ for every such $\theta$, and for $\theta=\theta'$ and $\theta=\theta''$ as well by Fatou's lemma. Hence, the solution $J_1+J_2$ of \eqref{eq:J-IntEq} also belongs to $\Jc_{\theta'}$ and $\Jc_{\theta''}$, and the uniqueness in Theorem~\ref{thm:IntEq} yields $J^{\theta'}=J^{\theta''}=J_1+J_2$ a.e. By Theorem~\ref{thm:InvMarg} at $\theta'$, this solution is an inverse marginal, which we denote by $J$. Thus, \eqref{eq:J-IntEq} has the same inverse-marginal solution $J$ in $\Jc_\theta$ for every $\theta\in[\theta',\theta'']$. In particular, the two tilting parameters lead to the same solution \eqref{eq:InvProblemSol} of problem \eqref{eq:InvProblem}, since this solution depends on the tilting parameter only through $J$. This concludes the proof.

\subsection{Auxiliary results for the proof of Proposition~\ref{prop:TiltIndep}}\label{app:Aux-Tilt}
The following two lemmas were used in Appendix~\ref{app:TiltIndep}. Throughout, the assumptions of Proposition~\ref{prop:TiltIndep} are in force, $H$ and $M$ are as in Appendix~\ref{app:TiltIndep}, and $\bar\theta:=\frac12(\theta'+\theta'')$.
\begin{lemma}\label{lem:TiltBound}
The function $H$ in \eqref{eq:H-def} is analytic in the open strip $\{\theta-\ii\xi:\,\theta'<\theta<\theta'',\ \xi\in\Rb\}$ and satisfies
\begin{equation}\label{eq:H-L2}
	\int_\Rb|H(\theta-\ii\xi)|^2\,\dd\xi\le M^2,\qquad\theta'<\theta<\theta''.
\end{equation}
\end{lemma}
\begin{proof}
We start with the numerator in \eqref{eq:H-def}. Let $G(\sigma):=\int_0^\infty y^{\sigma-1}I_2(y)\,\dd y$ for $\sigma$ in the closed strip $\{\theta-\ii\xi:\,\theta'\le\theta\le\theta'',\ \xi\in\Rb\}$. For $\theta\in(\theta',\theta'')$, the Cauchy--Schwarz inequality on $(0,1)$ and on $(1,\infty)$ yields $\int_0^\infty y^{\theta-1}|I_2(y)|\,\dd y\le\|I_2\|_{\Lc_{\theta'}}/\sqrt{2(\theta-\theta')}+\|I_2\|_{\Lc_{\theta''}}/\sqrt{2(\theta''-\theta)}$, and the right side is bounded on compact subsets of $(\theta',\theta'')$. Thus, the integral that defines $G$ converges absolutely and locally uniformly for $\theta'<\operatorname{Re}\sigma<\theta''$, so $G$ is analytic there, and $G(\theta-\ii\cdot)=\mathcal{F}_\theta I_2$ for $\theta\in[\theta',\theta'']$ by \eqref{eq:Ft}, in which the integral is understood in the sense of Plancherel's theorem for $\theta=\theta'$ and $\theta=\theta''$. In turn, \eqref{eq:Lc-Plancherel} and \eqref{eq:tilt-interp} give
\begin{equation}\label{eq:G-L2}
	\int_\Rb|G(\theta-\ii\xi)|^2\,\dd\xi=2\pi\|I_2\|_{\Lc_\theta}^2\le2\pi M_0^2,\qquad\theta'<\theta<\theta''.
\end{equation}
As $\theta\downarrow\theta'$, the function $y\mapsto y^{\theta-\theta'}I_2(y)$ converges to $I_2$ in $\Lc_{\theta'}$ by dominated convergence with the majorant $\big(2y^{2\theta'-1}+y^{2\theta''-1}\big)I_2(y)^2$, and its transform with tilting parameter $\theta'$ is $\mathcal{F}_\theta I_2$ by \eqref{eq:Ft}. Therefore, $G(\theta-\ii\cdot)\to\mathcal{F}_{\theta'}I_2$ in $L^2(\Rb)$ by \eqref{eq:Lc-Plancherel}, and similarly $G(\theta-\ii\cdot)\to\mathcal{F}_{\theta''}I_2$ as $\theta\uparrow\theta''$.

Next, let $\Phi(\sigma):=\Eb[Z^{1-\sigma}]$ for $\sigma$ in the closed strip, so that $H=G/\Phi$ and \eqref{eq:SymbolBound} reads $|\Phi(\theta-\ii\xi)|\ge c\,\ee^{-C\xi^2}$. By dominated convergence with the majorant $Z^{1-\theta'}+Z^{1-\theta''}$, $\Phi$ is continuous on the closed strip and analytic in the open strip. Thus, $H$ is analytic in the open strip, since $\Phi$ has no zeros there by \eqref{eq:SymbolBound}. Furthermore, as $\theta\downarrow\theta'$, $H(\theta-\ii\cdot)$ converges to $H(\theta'-\ii\cdot)$ in $L^2(-R,R)$ for every $R>0$, since $G(\theta-\ii\cdot)\to G(\theta'-\ii\cdot)$ in $L^2(\Rb)$ and $1/\Phi$ is continuous, hence bounded, on the compact set $\{\theta-\ii\xi:\,\theta'\le\theta\le\theta'',\ |\xi|\le R\}$. Similarly, $H(\theta-\ii\cdot)$ converges to $H(\theta''-\ii\cdot)$ in $L^2(-R,R)$ as $\theta\uparrow\theta''$.

It only remains to show \eqref{eq:H-L2}. Let $\psi$ be a complex-valued smooth function on $\Rb$ with support in $[-r,r]$ for some $r>0$ and with $\int_\Rb|\psi(\eta)|^2\,\dd\eta\le1$, and set $H_\psi(\sigma):=\int_\Rb H(\sigma-\ii\eta)\,\psi(\eta)\,\dd\eta$ for $\sigma$ in the closed strip. The function $H_\psi$ is analytic in the open strip, since $H$ is, and it is continuous on the closed strip, by the convergence of $H(\theta-\ii\cdot)$ at the two boundary lines shown above. By the Cauchy--Schwarz inequality, $|H_\psi|\le M$ on the two boundary lines, and $|H_\psi(\theta-\ii\xi)|^2\le\int_{\xi-r}^{\xi+r}|H(\theta-\ii\eta)|^2\,\dd\eta\le2\pi M_0^2\,c^{-2}\ee^{2C(|\xi|+r)^2}$ in the open strip, in which the last inequality follows from \eqref{eq:SymbolBound} and \eqref{eq:G-L2}. Thus, $|H_\psi|\le M$ in the open strip by the Phragm\'en--Lindel\"of theorem, see \cite[Theorem~12.9]{Rudin1987}, applied to a constant multiple of $z\mapsto H_\psi\big(\bar\theta-\ii(\theta''-\theta')z/\pi\big)$ with $\alpha=1/2$. In particular, $\big|\int_\Rb H(\theta-\ii\eta)\,\psi(\eta)\,\dd\eta\big|\le M$ for $\theta'<\theta<\theta''$. Since $\psi$ is arbitrary, \eqref{eq:H-L2} follows.
\end{proof}

\begin{lemma}\label{lem:Strip}
There exists a measurable function $u$ on $\Rb$ such that, for every $\theta\in(\theta',\theta'')$, $\ee^{\theta t}u$ is square integrable and $H(\theta-\ii\cdot)$ is its Fourier transform.
\end{lemma}
\begin{proof}
By Lemma~\ref{lem:TiltBound}, the function $z\mapsto H(-\ii z)$ is analytic in the strip $\{z:\,\theta'<\operatorname{Im} z<\theta''\}$, and its restrictions to horizontal lines are bounded in $L^2(\Rb)$. This is the hypothesis of the Paley--Wiener theorem for the upper half-plane, see \cite[Theorem~19.2]{Rudin1987}, with the strip in place of the half-plane. The proof of that theorem applies verbatim up to its formula~(16), once the line $\operatorname{Im} z=1$ is replaced by the line $\operatorname{Im} z=\bar\theta$ and the range $(0,\infty)$ of $y=\operatorname{Im} z$ by $(\theta',\theta'')$. By the inversion formula, see \cite[Theorem~9.13$(d)$]{Rudin1987}, and with $-t$ in place of $t$, it provides the function $u$.
\end{proof}

\subsection{Proof of Corollary~\ref{cor:TiltLevy}}\label{app:TiltLevy}
Let $\theta'<\theta''$ be two tilting parameters as in the statement. By Proposition~\ref{prop:TiltIndep}, it suffices to show that \eqref{eq:SymbolBound} holds. Let $(A,\nu,\gamma)$ be the L\'evy--Khintchine triplet of $\log Z$, see \cite[Theorem~8.1]{Sato1999}, and let $N_1(\theta):=\int_{|x|>1}\ee^{(1-\theta)x}\,\nu(\dd x)$ and $N_2(\theta):=\int_{|x|\le1}\ee^{(1-\theta)x}x^2\,\nu(\dd x)$. Since $\Eb[Z^{1-\theta'}]$ and $\Eb[Z^{1-\theta''}]$ are finite by Assumption~\ref{asmp:IntEq}, the L\'evy--Khintchine formula of \cite[Theorem~25.17]{Sato1999} yields, for $\xi\in\Rb$ and $\theta\in[\theta',\theta'']$,
\begin{align*}
	\big|\Eb\big[Z^{1-\theta+\ii\xi}\big]\big|
	&=\Eb\big[Z^{1-\theta}\big]\exp\Big(-\frac{A}{2}\,\xi^2-\int_{\Rb}\ee^{(1-\theta)x}\big(1-\cos(\xi x)\big)\,\nu(\dd x)\Big)\\
	&\ge\Eb\big[Z^{1-\theta}\big]\exp\Big(-\frac{A}{2}\,\xi^2-2N_1(\theta)-\frac{\xi^2}{2}\,N_2(\theta)\Big)\\
	&\ge c_0\exp\Big(-2\bar N_1-\frac{A+\bar N_2}{2}\,\xi^2\Big)=c\,\ee^{-C\xi^2},
\end{align*}
in which $c_0:=\min_\theta\Eb[Z^{1-\theta}]$ and $\bar N_j:=\sup_\theta N_j(\theta)$ over $[\theta',\theta'']$, $c:=c_0\,\ee^{-2\bar N_1}$, and $C:=\frac12(A+\bar N_2)$. The first inequality holds since $1-\cos(\xi x)\le\min\{2,\xi^2x^2/2\}$, and the second one since, on $[\theta',\theta'']$, $\Eb[Z^{1-\theta}]$ is positive and continuous and $N_1$ and $N_2$ are bounded. Since $c$ and $C$ do not depend on $\xi$ and $\theta$, this is \eqref{eq:SymbolBound}.

\end{document}